\documentclass{article}
\usepackage{arxiv}
\usepackage{enumitem}
\usepackage{mystyle}
\usepackage{caption}
\usepackage{subcaption}
\usepackage{tikz}
\usepackage{pgfplots}
\usepgfplotslibrary{fillbetween}
\pgfplotsset{compat=1.18}
\usepackage{silence}
\usepackage[utf8]{inputenc} % allow utf-8 input
\usepackage[T1]{fontenc}    % use 8-bit T1 fonts
\usepackage{hyperref}       % hyperlinks
\usepackage{url}            % simple URL typesetting
\usepackage{booktabs}       % professional-quality tables
\usepackage{amsfonts}       % blackboard math symbols
\usepackage{nicefrac}       % compact symbols for 1/2, etc.
\usepackage{microtype}      % microtypography
\usepackage{lipsum}		    % Can be removed after putting your text content
\usepackage{graphicx}
\usepackage{natbib}
\usepackage{doi}

\title{Hierarchical Representation of Uncertainty in Regression Tree Structures}

\author{
    Ricky S. Tran
    \qquad
    Giles Hooker\\
    Department of Statistics and Data Science\\
    University of Pennsylvania
}

\renewcommand{\shorttitle}{\textit{arXiv} Template}

\hypersetup{
pdftitle={Representing Uncertainty In Regression Tree Structures},
pdfsubject={q-bio.NC, q-bio.QM},
pdfauthor={Ricky S.~Tran, Giles~Hooker},
pdfkeywords={First keyword, Second keyword, More},
}

\begin{document}
\maketitle

\begin{abstract}
Regression trees are well known for their structural instability, as small perturbations to the training data can lead to substantially different tree structures. Characterizing the uncertainty associated with individual splitting decisions made by the Classification and Regression Tree (CART)  \cite{breiman84} algorithm, however, is challenging due to the sequential and data-dependent nature of tree construction. Complementing the inferential questions addressed by \citet{neufeld22}, we propose a selective pairwise hypothesis test comparing the expected gains of two candidate splits at a given node, conditional on the sequence of splits giving rise to the node. This formulation leads to a composite null hypothesis, for which we construct a conservative test by taking the supremum of the conditional tail probability over the null parameter space, which controls the Type 1 error rate. Due to the intractability of the conditional tail probability, we develop Monte Carlo procedures to approximate this optimization, including an importance sampling approach that improves computational efficiency. We establish asymptotic properties of the importance-weighted estimator and use the estimated Monte Carlo standard error and relative effective sample size to guide the numerical search. The proposed pairwise tests serve as building blocks for constructing confidence sets for the choice of splitting feature and cutpoint. The resulting framework provides a hierarchical representation of uncertainty in the observed tree, in which inference at each internal node is interpreted conditionally on the preceding splits along its branch. We evaluate the proposed methodology through simulation studies and illustrate its use in a real data application. 
\end{abstract}

% keywords can be removed

%%%%%%%%%%%%%%%%%%%%%%%%%%%%%%%%%%%%%%%%%%%%%%%%%%%
%%%%%%%%%%%%%%%%%%%%%%%%%%%%%%%%%%%%%%%%%%%%%%%%%%%
\section{Introduction}
%%%%%%%%%%%%%%%%%%%%%%%%%%%%%%%%%%%%%%%%%%%%%%%%%%%
%%%%%%%%%%%%%%%%%%%%%%%%%%%%%%%%%%%%%%%%%%%%%%%%%%%

Regression trees are widely used in statistical learning due to their interpretability and ability to capture complex relationships between features and a response variable.  The Classification and Regression Tree algorithm (CART; \cite{breiman84}) recursively partitions the feature space into increasingly homogeneous regions by selecting at each node the split that maximizes the observed reduction in squared error. The resulting tree provides a hierarchical representation of the relationship between the features and the response, with terminal nodes defining subgroups that are easy to describe and interpret. 

The concern with statistical uncertainty in tree-structured models dates back to early work on significance testing in Automatic Interaction Detection (AID) \citep{kass75, worsley78} and subsequent work on the selection of multiway partitions \citet{biggs91}. A more recent approach \citet{xin22} in the context of classification trees is to enumerate all nearly optimal sparse trees, known as the Rashomon set, allowing for the exploration of alternative tree structures with comparable predictive performance. Our interest, in contrast, lies in quantifying uncertainty in the individual splitting decisions made by CART while preserving the hierarchical nature of the tree structure. 

Because regression trees are constructed sequentially, each split is  determined within a region defined by preceding splits. As a result, statistical inference at any node accross levels that ignores the data-dependent nature of this hierarchical construction may be subject to selection bias. In the general framework of selective inference, \citet{fithian17} formalize the distinction between selection and inference through the filtration
\begin{align}\label{filtration}
\mathcal{F}_0 \ \underbrace{\subseteq}_{\text{used for selection}}\ 
\mathcal{F}(\mathbf{1}_A(Y)) \ 
\underbrace{\subseteq}_{\text{used for inference}}\ 
\mathcal{F}(Y),
\end{align}
where $A$ denotes the selection event and $\mathcal{F}_0$ represents the information available before observing $Y$. This process of "carving" just enough information for inference is preferable to data splitting, although the two share the same underlying goal, the latter may discard more information than is necessary for inference. In the context of regression trees, the selection information arises naturally from the sequence of splitting decisions made by CART. Thus, a natural question is how reliable the splitting decisions in the fitted tree are. Can the observed split at each node be statistically distinguished from alternative candidate splits? 

A related inferential problem was considered by \citet{neufeld22}, who developed selective inference procedures to test hypotheses and construct confidence intervals for the difference in mean responses between sibling regions and the mean response within an individual region. Two aspects of their development are particularly relevant to our methodology: the characterization of the selection event and the specification of the inferential target. The former is determined by the splitting criterion and the sequence of splitting decisions made by CART, whereas the latter depends on the particular inferential questions of interest. Although \eqref{filtration} may be interpreted from left to right, the particular choice of inferential target may, through additional conditioning, simplify the characterization of the selection event, and consequently, the conditional distribution used for inference. In particular, each of the targets considered by \citet{neufeld22} can be expressed as a linear contrast of the population mean vector, resulting in a one-dimensional parameter of interest. By additionally conditioning on their sufficient statistics for the nuisance parameters, the selection event can be characterized by a collection of quadratic inequalities in a single variable. Under their assumed Gaussian model, exploiting the independence of orthogonal projections then reduces the problem to inference under a univariate truncated Gaussian distribution.

Our initial focus is on testing the significance of the splitting decisions made by CART. Specifically, we test whether a selected split has greater expected gain than alternative splits, conditional on the branch constructed by CART thus far. As suggested by the preceding paragraph, addressing this question directly presents a high-dimensional inference problem. As we show in Section~\ref{sec:2}, each gain can be expressed as the square of a linear contrast of the response, so simultaneously comparing the expected gains accross all candicate splits involves at least as many degrees of freedom as the number of candidate splits, except in the trivical case where only one split is possible. This complexity motivates us to pursue a more tractable objective: developing a procedure for pairwise comparisons. With this reduction, the resulting inferential problem involves a two-dimensional parameter and a composite null hypothesis. 

For two candidate splits $s$ and $s'$ at a given node, we consider the pairwise hypothesis test $H_0: \E[\operatorname{Gain}(s)\le \E[\operatorname{Gain}(s')]$ against $H_1: \E[\operatorname{Gain}(s)]>\E[\operatorname{Gain}(s')]$. We begin by characterizing the null parameter space, whose boundary consists of two intersecting lines in $\R^2.$ Following a conditioning approach similar to \citet{neufeld22}, we construct a selective p-value and establish Type 1 error control for the resulting test. We then characterize the selection event through a collection of quadratic inequalities. Unlike the setting considered by \cite{neufeld22}, the resulting conditional distribution does not admit a convenient univariate truncated Gaussian representation. We therefore formulate the computation of the selective p-value as an optimization problem over the null parameter space, seeking the least favorable null parameter. To approximate this optimization, we first consider a direct Monte Carlo (MC) procedure ( Appendix~\ref{appD}), and develop a more computationally efficient importance sampling procedure that avoids repeated checks of the branch-preservation conditions. We establish the asymptotic properties of the importance-weighted estimator and introduce diagnostics to guide the search along the boundary of the null parameter space. Finally, we use the proposed pairwise tests to approximate two types of confidence sets that characterize uncertainty in the choice of splitting feature and cutpoint. By annotating the observed tree with these confidence sets, we represent structural uncertainty in a hirarchical manner, with each annotation interpreted conditionally on the preceding splits along the corresponding branch.  

The remainder of the paper is organized as follows. Section~\ref{sec:2} briefly reviews the CART algorithm, reformulates the CART gain, and provides an informal discussion on the selective inference framework and its developement for regression trees by \cite{neufeld22}. Section~\ref{sec:3} develops the selective inference framework. Section~\ref{sec:4} and Section~\ref{sec:5} present the main Monte Carlo procedure and the construction of approximate confidence sets, respectively. Section~\ref{sec:6} evaluates the proposed methodology through simulation studies, followed by an application to the diamonds dataset in R in Section~\ref{sec:7}. Section~\ref{sec:8} concludes with a discussion. Proofs, a discussion of extensions beyond the assumed response distribution, and a bounded-region search approach are provided in the appendices.

%%%%%%%%%%%%%%%%%%%%%%%%%%%%%%%%%%%%%%%%%%%%%%%%%%%
%%%%%%%%%%%%%%%%%%%%%%%%%%%%%%%%%%%%%%%%%%%%%%%%%%%
\section{Background}
%%%%%%%%%%%%%%%%%%%%%%%%%%%%%%%%%%%%%%%%%%%%%%%%%%%
%%%%%%%%%%%%%%%%%%%%%%%%%%%%%%%%%%%%%%%%%%%%%%%%%%%
\label{sec:2}

%%%%%%%%%%%%%%%%%%%%%%%%%%%%%%%%%%%%%%%%%%%%%%%%%%%
\subsection[Regression Trees and the CART Algorithm]{Regression Trees and the CART Algorithm \citep{breiman84}}
%%%%%%%%%%%%%%%%%%%%%%%%%%%%%%%%%%%%%%%%%%%%%%%%%%%
\label{subsec:CART}

Consider a regression setting with n observations $D_n=\{(X_i,Y_i)\}_{i=1}^{n}$, where $X_i\in\mathbb R^p$ is a $p$-dimensional feature vector and $Y_i\in\mathbb R$ is a continuous response. Let $d_n=\{(x_i,y_i)\}_{i=1}^{n}$ denote the observed data, with feature matrix $x\in\R^{n\times p}$ and response vector $y\in\R^n$.

The CART algorithm is applied to the observed sample \(d_n\), resulting in a binary regression tree \(\T_x(y)\). The tree is constructed recursively by selecting splits that maximize the reduction in squared error. This recursive splitting continues until a pre-specified stopping criterion is met. The resulting tree is then pruned to avoid overfitting; see
\citet{breiman84} for details. 

Let $\mathcal N(\T_x(y))$ denote the set of nodes in the fitted tree. Each node $j\in\mathcal N(\T_x(y))$ induces to a region $R_j(y;x)\subseteq\mathbb R^p$, containing $n_j(y;x)=\sum_{i=1}^{n}\mathbf 1\{x_i\in R_j(y;x)\}$ observations. 
At node $j$, CART considers a set of candidate
splits, denoted by \(\S_j(y;x)\). Each candidate split $s=(k,c)$, where $k\in\{1,\ldots,p\}$ and $c\in\R$, partitions the region $R_j(y;x)$ into two child regions,
\begin{align*}
    R_{j,s}^{L}(y;x)=
\{z\in R_j(y;x):z^k<c\}\ \text{ and }\ R_{j,s}^{R}(y;x)
=
\{z\in R_j(y;x):z^k\geq c\}.
\end{align*}
Let $n_{j,s}^{L}(y;x)$ and $n_{j,s}^{R}(y;x)$ denote the corresponding numbers of observations, and let $\bar y_{j,s}^{L}(y;x)$ and $\bar y_{j,s}^{R}(y;x)$ denote their sample mean responses. Similarly, let $\bar y_j(y;x)$ denote the sample mean response in node j. 

For a candidate split $s\in\mathcal S_j(y;x)$, the empirical reduction in residual sum of squares is
\begin{equation}
\begin{aligned}
g_{j,s}(y)
&=
\sum_{i:x_i\in R_j(y;x)}
\left\{y_i-\bar y_j(y;x)\right\}^2
-
\left[
\sum_{i:x_i\in   R_{j,s}^L(y;x)}\{y_i-\bar y_{j,s}^L(y;x)\}^2
\right.\\
&\qquad \qquad \qquad \qquad \qquad \qquad \qquad \left. 
+
\sum_{i:x_i\in  R_{j,s}^R(y;x)}\{y_i-\bar y_{j,s}^R(y;x)\}^2
\right]
\end{aligned}
\label{eq:gain}
\end{equation}
\begin{comment}
where
\begin{align*}
    \bar y_j(y;x)&=\frac{1}{n_j(y;x)}\sum_{i:x_i\in R_j(y;x)}y_i, \qquad n_j(y;x)=\sum_{i=1}^n \1\{x_i\in R_j(y;x)\},\\
    \bar y_{j,s}^L(y;x)&=\frac{1}{n_{j,s}^L(y;x)}\sum_{i:x_i\in R_{j,s}^L(y;x)}y_i, \qquad n^L_{j,s}(y;x)=\sum_{i=1}^n \1\{x_i\in R_{j,s}^L(y;x)\},\\
    \bar y_{j,s}^R(y;x)&=\frac{1}{n_{j,s}^R(y;x)}\sum_{i:x_i\in R_{j,s}^R(y;x)}y_i,\qquad
    n_{j,s}^R(y;x)=\sum_{i=1}^n \1\{x_i\in R_{j,s}^R(y;x)\}.
\end{align*}
\end{comment}

\begin{figure}[htbp]
\centering
\includegraphics[width=0.55\textwidth]{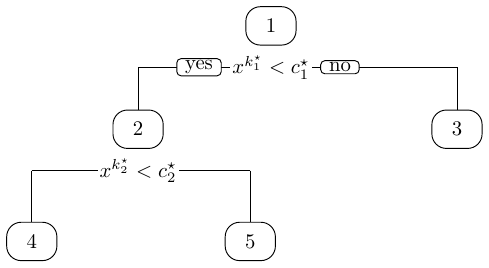}
\caption{An example of a regression tree obtained using the CART algorithm.}
\label{fig:tree}
\end{figure}

Among all candidate splits, including those of the same feature and different ones, CART chooses one with the largest observed gain. Denote the selected observed split at node $j$ by $s_{j}^\star(y;x)=(k^\star_j,c^\star_j)$ such that 
\[
s_{j}^\star(y;x)= \arg\max_{s\in\S_j(y;x)}g_{j,s}(y).
\] 
This split divides the feature space, and data set, into two daughter nodes which are then also split using the same criterion. 
The resulting regression tree $\T_x(y)$ defines a piecewise-constant prediction function $\widehat\mu_{\T_x(y)}$. For each terminal node (or leaf) $\tau$ of the tree — e.g. nodes 3, 4, and 5 in Figure~\ref{fig:tree} — the fitted value is given by the sample mean response of the training observations in the corresponding region $R_\tau(y;x)$. In particular, for any new $x_{n+1}$, its predicted response is
\[
\widehat\mu_{\T_x(y)}(x_{n+1}) = \sum_{\tau} \bar{y}_{R_\tau(y;x)} \1\{x_{n+1}\in R_\tau(y;x)\}.
\]

Throughout the paper, we condition on the observed feature matrix $X=x$ and assume that the response vector follows the Gaussian model
\[Y\sim N_n(\mu,\sigma^2I_n),\]
where $\mu\in\mathbb R^n$ is an unknown mean vector and $\sigma^2>0$ is known. All probabilities and expectations are therefore taken w.r.t. the conditional distribution of $Y$ given $X=x$. To simplify notation, we omit the dependence on $(y;x)$ when no ambiguity arises.

%%%%%%%%%%%%%%%%%%%%%%%%%%%%%%%%%%%%%%%%%%%%%%%%%%%
\subsection{Alternative Representation of CART Gain}
%%%%%%%%%%%%%%%%%%%%%%%%%%%%%%%%%%%%%%%%%%%%%%%%%%%
\label{subsec:CART_gain}

The CART splitting criterion admits a convenient representation as a quadratic function of the response vector. In particular, the reduction in residual sum of squares associated with a candidate split can be written as the squared of a normalized linear contrast. This representation provides the foundation for the pairwise selective test devloped in Section~\ref{sec:3}. 

Fix $j\in N(\T_x(y))$ and a candidate split $s\in S_j.$        
%%%%%%%%%%%%%%%%%%%%%%%%%%%%%%%%%%%%%%%%%%%%%%%%%%%
%%%%%%%%%%%%%%%%%%%% LEMMA 1 %%%%%%%%%%%%%%%%%%%%%%
%%%%%%%%%%%%%%%%%%%%%%%%%%%%%%%%%%%%%%%%%%%%%%%%%%%
\begin{lemma}[Rank-one representation of CART gain] For any candidate split $s\in\mathcal S_j$, the observed CART gain satisfies
    \label{lem1}
    \begin{align}
        g_{j,s}(y)
        &=\frac{n_{j,s}^L n_{j,s}^R}{n_j}
        \left\{\bar y_{j,s}^L-\bar y_{j,s}^R\right\}^2=(a_{j,s}^\top y)^2,
        \label{eq:lem1}
    \end{align}
    where $a_{j,s}=\sqrt{\frac{n_{j,s}^Ln_{j,s}^R}{n_j}}
    \varphi\in \R^{n\times 1}$ with $\varphi_i=\begin{cases}
        1/n_{j,s}^L & \rm{if }\  x_i\in R_{j,s}^L,\\
        -1/n_{j,s}^R & \rm{otherwise},\end{cases}$ and $||a_{j,s}||_2=1$.

    Equivalently, we can write $g_{j,s}(y)=y^\top M_{j,s}y,$ where $M_{j,s}=a_{j,s}a_{j,s}^\top,$ where $M_{j,s}$ is symmetric, positive semidefinite, and has rank one.  
\end{lemma}
\begin{proof}
    See Appendix~\ref{appA}.
\end{proof}
%%%%%%%%%%%%%%%%%%%%%%%%%%%%%%%%%%%%%%%%%%%%%%%%%%%
%%%%%%%%%%%%%%%%%%%%%%%%%%%%%%%%%%%%%%%%%%%%%%%%%%%
%%%%%%%%%%%%%%%%%%%%%%%%%%%%%%%%%%%%%%%%%%%%%%%%%%%

The rank-one representation shows that the empirical gain associated with a candidate split depends on the reponse vector only through the scalar projection $a_{j,s}^\top y.$ This fact allows us to characterize the gain functions associated with candidate splits in $\S_j$ by their corresponding contrast directions.  

To formalize the inferential target, define the random gain associated with candidate split $s$ as $G_{j,s}(Y) =(a_{j,s}^{\top}Y)^2.$  Then, under the Gaussian response model, we have
\begin{align}
    a_{j,s}^{\top}Y\sim N(a_{j,s}^{\top}\mu,\sigma^2),
\end{align} since $||a_{j,s}||_2=1$. Thus,
\begin{align}
\label{exp:gain}
    \E_\mu[G_{j,s}(Y)]=(a_{j,s}^{\top}\mu)^2+\sigma^2.
\end{align}

We consider two distinct candidate splits $s,s'\in\mathcal \S_j$. Define their random gain difference by $\Delta_j(s',s)
=G_{j,s'}(Y)-G_{j,s}(Y)$, with corresponding observed gain difference $\widehat\Delta_j(s',s) =g_{j,s'}(y)-g_{j,s}(y).$ By \eqref{exp:gain}, the expected-gain difference satisfies
\begin{align}
\label{exp:gain_diff}
\E_\mu[\Delta_j(s',s)]=(a_{j,s'}^{\top}\mu)^2-(a_{j,s}^{\top}\mu)^2.
\end{align}

The identity in \eqref{exp:gain_diff} shows that the expected-gain difference between two candidate splits depends on the population mean vector $\mu$ only through its projections onto the two corresponding gain contrast directions. In the next section, we exploit this representation to construct the test for pairwise expected-gain comparisons, accounting for the data-dependent selection of a node. 

%%%%%%%%%%%%%%%%%%%%%%%%%%%%%%%%%%%%%%%%%%%%%%%%%%%
\subsection{Selective Inference for Regression Trees}
%%%%%%%%%%%%%%%%%%%%%%%%%%%%%%%%%%%%%%%%%%%%%%%%%%%

We devote this subsection first to an informal discussion of the selective inference framework; see \citet{fithian17} and \cite{taylor15selective} for a more rigorous motivation and treatment, and second to an overview of the development of selective inference for regression trees by \cite{neufeld22}. 

Suppose that there is a parameter of interest $\eta$ on which we would like to conduct inference. The classical framework tells us that we first specify a probability model which, we hope a priori, contains the true distribution generating the response $Y,$ whose realizations are then used for inference. There are two considerations of this process that seems dubious upon careful reflection. One is the notion of "carrying out inference afresh" whenever we pose an inferential question, and the second concerns the practice of formulating inferential questions after performing some data analysis. The former may be too restrictive in that we insist on obtaining new realizations whenever we wish to conduct inference, whereas the latter may be too permissive in that we get to pick the inferential questions we entertain after the fact, without accounting for the initial process during which we have already seen (some part of) the data. The selective inference framework seeks to accommodate these two by allowing us to conduct valid inference using the same data (with validity defined below), effectively separating the inferential process into stages while accounting for the information that has led us to the inferential questions of interest, although much of the methodological development has been motivated by the problem of conducting valid inference following data-driven model selection; e.g. see \citep{lee14, lee16}. As argued in \citet{fithian17}, this framework not only is fundamentally a fair game for inference, comparable to that of data splitting, but may also yield more powerful procedures, provided that the selection process does not use up the information available in the sample. 

Let $A$ denote the event accounting for the aforementioned initial process that sparks our interest in conducting inference on $\eta,$ which we refer to as the selection event. For example, in constructing a regression tree via the CART algorithm, once node $j$ has been constructed, we may become interested in conducting inference on a parameter associated with that node, but we must account for $A$, which, here, contains all realizations of $Y$ for which applying the CART algorithm also yields regression trees in which node $j$ also appears, or equivalently the region of the feature space induced by node $j$. Suppose we propose a p-value $p(Y)$ for the test $H_0:\eta\in \Theta_0$, where $\Theta$ denotes the parameter space and $\Theta_0$ denotes the null parameter space. We say the test is valid if it controls the selective Type $1$ error at level $\alpha$, i.e. 
\begin{align}
    \P_{\eta}\left\{p(Y)\le \alpha \mid A\right\}\le \alpha \text{ for all } \eta\in \Theta_0.
\end{align}

On the other hand, we are also interested in constructing a confidence set ($\operatorname{CS}$) for $\eta$ by inverting a family of selective tests of the hypotheses $H_0:\eta=\eta_0$ for $\eta_0 \in \Theta$. Let $p_{\eta_0}(Y)$ denote the corresponding valid selective p-value, then the $\operatorname{CS}$ is defined as 
\begin{align}
    \operatorname{CS}(Y)=\{\eta_0\in \Theta: p_{\eta_0}(Y)>\alpha\},
\end{align} and thus achieves at least ($1-\alpha$)-selective coverage for the parameter $\eta,$ in the sense that 
\begin{align}
    \P_{\eta}\left\{\eta\in \operatorname{CS}(Y)\mid A\right\}\ge 1-\alpha \text{ for all } \eta\in \Theta.
\end{align}

The test developed in Section 3 of \cite{neufeld22} for inference on a pair of sibling regions is more relavent to our paper, although inference on a single region is developed in a very similar fashion. There are several main ingredients that need characterizing in this upgraded framework: the selection event $A$, the conditional distribution of the response $Y|A$, and the conditional distribution of the test statistic $\psi(Y)\mid A,$ for some $\psi:\R^n \to \R^m.$ In their setting, following the notations in previous subsections, at node $j$ and given a candidate split $s,$ $\psi$ is a linear contrast with $m=1$ such that $\psi(Y)=\nu_{j,s}^\top Y,$ where $\nu_{j,s}$'s $i$th entry is given by $\1\{x_i\in R_{j,s}^L\}/n^L_{j,s}- \1\{x_i\in R_{j,s}^R\}/n_{j,s}^R.$ Conceptually, if we were to test in the unconditional setting, we would project $Y$ onto the direction of interest $\nu_{j,s},$ to perform inference and to eliminate the nuisance parameter, condition on the projection of $Y$ onto the orthogonal complement of $\nu_{j,s}$ via its sufficient statistics. In the selective setting, this procedure additionally needs to account the $A,$ which is characterized by a collection of contraints expressed in terms of the gain function. In particular, $A$ is the union of sets of realizations of $Y$ that yield all possible branches leading to the same node region associated with node $j$ in the fitted tree \footnote{See Section 4 of \cite{neufeld22} for a formal chracterization of the branch event. Intuitively, the branch event concerns a fixed sequence fo ancestor splits, whereas a coarser event allows for branches up to different permutations of the ancestor splits that induce the same node region.}. As a result, the decomposition of $Y$ yields a convenient characterization of each branch event, whose constraints are quadratic inequalities in one parameter and the resulting conditional distribution of the test statistic is a univariate Gaussian random variable restricted to intervals characterizing $A.$ Selective Type I error control follows as a special case of Proposition 3 of \cite{fithian17}. Since the resulting conditional inference problem involves a single parameter, the testing procedure can be developed analogously to that in the classical inference framework. 

Observe that the contrast used here is the unnormalized contrast developed in Lemma~\ref{lem1}, which is sufficient for their testing problem since the scaling factor cancels out in their proposed p-values. In our case, since each gain can be expressed in terms of a normalized contrast as in Lemma~\ref{lem1} and we wish to compare the expected gain difference of two candidate splits, the two contrast directions give rise to a two-dimentional parameter space. Hence, our testing problem involves a composite null hypothesis. Secondly, an analogous decomposition and conditioning technique leads to quadratic inequalities in two variables, so that the branch event is characterized by the intersection of quadric regions defined by these inequalities in $\R^2.$ Unlike in the univariate setting, it is not straightforward to characterize such a region, let alone evaluate probabilities under the bivariate Gaussian distribution truncated to that region. For clarity, our framework concerns the branch event that preserves the observed ordered sequence of ancestor splits leading to node $j,$ denoted $\B_j(y;x).$

With such difficulties in mind, it appears that developing valid testing procedures in this setting calls for computational approaches to approximating the selective p-values. The next two sections of the paper focus on developing a valid selective testing procedure for pairwise comparison and a computational method for appoximating its p-value.

%%%%%%%%%%%%%%%%%%%%%%%%%%%%%%%%%%%%%%%%%%%%%%%%%%%
%%%%%%%%%%%%%%%%%%%%%%%%%%%%%%%%%%%%%%%%%%%%%%%%%%%
\section{Pairwise Selective Inference for CART Splits}\label{sec:3}
%%%%%%%%%%%%%%%%%%%%%%%%%%%%%%%%%%%%%%%%%%%%%%%%%%%
%%%%%%%%%%%%%%%%%%%%%%%%%%%%%%%%%%%%%%%%%%%%%%%%%%%

The workhorse of our representation of uncertainty is a test to determine whether the gains of two candidate splits are equal in expectation, conditional on the selection of the nodes higher in the tree. Fix a node $j$ in the observed CART tree and consider an ordered pair of distinct candidate splits
$s,s'\in\mathcal \S_j.$ Our inferential target is the population expected-gain difference $\E_\mu[\Delta_j(s',s)].$ We consider the one-sided null hypothesis
\begin{equation}
    H_0(s,s'):\ \E_\mu[\Delta_j(s',s)]\leq 0.
    \label{eq:pairwise-hypothesis}
\end{equation}

As discussed in Section~\ref{sec:2} and Equation~\eqref{exp:gain_diff}, the gain functions associated with $s$ and $s'$ depend on the response vector only through the two contrast directions $a_{j,s}$ and $a_{j,s'}$. To simplify the presentation, we introduce an orthonormal basis for the subspace spanned by the two contrast directions. The following theorem characterizes the geometry of the pairwise null parameter space.

\begin{theorem}[Geometry of the pairwise null]
\label{thm:pairwise-null}
Let $\W_{s,s'}=\operatorname{span}\{a_{j,s},a_{j,s'}\}\subseteq\R^n.$ Let $A_{s,s'}\in\mathbb R^{n\times2}$ have orthonormal
columns spanning $\mathcal W_{s,s'}$. Define
$U=A_{s,s'}^\top Y,$ and $\eta=A_{s,s'}^\top\mu.$ The null hypothesis
$H_0(s,s'):\E_\mu[\Delta_j(s',s)]\leq 0$
is equivalent to $\eta\in\Theta_0$, where
$\Theta_0
=\left\{\eta\in\mathbb R^2:
(c_{j,s'}^\top\eta)^2-(c_{j,s}^\top\eta)^2\leq0
\right\},$ where $c_{j,s}=A_{s,s'}^\top a_{j,s},$ and  $c_{j,s'}=A_{s,s'}^\top a_{j,s'}$ with $||c_{j,s}||_2=||c_{j,s'}||_2=1$. Consequently, $\Theta_0$ is the union of two opposite closed wedges in $\mathbb R^2$, with boundary
\begin{equation}
\begin{aligned}
\partial\Theta_0
={}&\{\eta:(c_{j,s'}-c_{j,s})^\top\eta=0\}
\cup\{\eta:(c_{j,s'}+c_{j,s})^\top\eta=0\}.
\end{aligned}
\label{eq:pairwise-null-boundary}
\end{equation}
\end{theorem}

\begin{proof}
    See Appendix~\ref{appB}.
\end{proof}

For example, consider $c_{j,s'}=\begin{pmatrix}1\\0\end{pmatrix},$ and $c_{j,s'}=\begin{pmatrix}0\\1\end{pmatrix},$ then the null parameter space is illustrated in Figure~\ref{fig:null-space-example1}.

\begin{figure}[htbp]
\centering
\begin{tikzpicture}[scale=0.5]
% Plotting window
\clip (-3.3,-3.3) rectangle (3.3,3.3);
% Upper wedge: y >= |x|
\fill[blue!15]
    (0,0) -- (-3.3,3.3) -- (3.3,3.3) -- cycle;
% Lower wedge: y <= -|x|
\fill[blue!15]
    (0,0) -- (-3.3,-3.3) -- (3.3,-3.3) -- cycle;
% Coordinate axes
\draw[->, gray]
    (-3.2,0) -- (3.2,0)
    node[right] {$x$};
\draw[->, gray]
    (0,-3.2) -- (0,3.2)
    node[above] {$y$};
% Boundary lines
\draw[blue, thick]
    (-3.2,-3.2) -- (3.2,3.2);
\draw[blue, thick]
    (-3.2,3.2) -- (3.2,-3.2);
% Origin
\node[below left] at (0,0) {$0$};
\end{tikzpicture}
\caption{$\Theta_0=\{(x,y)\in\mathbb R^2:x^2-y^2\leq0\}$}
\label{fig:null-space-example1}
\end{figure}

To control the selective Type I error rate, for each $\eta\in \Theta_0$, we need a $p$-value that conditions on regions of data that led CART to select $\E_\mu[\Delta_j(s',s)]\leq 0$ i.e. the observed branch. However, such a $p$-value with the test statistic $\Delta_j(s',s)$ depends on a nuisance parameter, the portion of $\mu$ in $\W_{s,s'}^\perp,$ defined in Theorem~\ref{thm:pairwise-null}. To remove this dependence, we condition on its sufficient statistic $\p_{\W_{s,s'}}^{\perp}Y$ where $\p_{\W_{s,s'}}^{\perp}=I_n-A_{s,s'}A_{s,s'}^\top.$ Moreover, since the null hypothesis is composite, we define the selective p-value by maximizing the conditional tail probability over the null parameter space. The resulting $p$-value is defined as 
\begin{align}\label{p_sel}
    p_{\rm sel}^{(s,s')}(y)=\sup_{\eta\in\Theta_0}\P_\eta
\left\{\Delta_j(s',s)\geq\widehat\Delta_j(s',s)\,\middle|\,\B_j(Y;x)=\B_j(y;x),\p_{\mathcal W_{s,s'}}^{\perp}Y=\p_{\mathcal W_{s,s'}}^{\perp}y\right\}.
\end{align}

The following theorem is analogous to Theorems 6 and 8 of \cite{neufeld22}.

\begin{theorem}
\label{thm:p_sel_validity}
The test based on the $p$-value $p_{\rm sel}^{(s,s')}(y)$ in \eqref{p_sel} controls the selective Type I error rate for $H_0(s,s'):\E_\mu[\Delta_j(s',s)]\leq 0.$ In particular, for all $\eta_0\in \Theta_0,$
\begin{align}\label{eq:pairwise-validity}
\P_{\eta_0}
\left\{
p_{\rm{sel}}^{(s,s')}(Y)\leq\alpha
\mid
\B_j(Y;x)=\B_j(y;x)
\right\}\leq\alpha, \text{ for all }\alpha\in [0,1].
\end{align}

Furthermore, \begin{align}\label{eq:psel_eta}
    p_{\rm sel}^{(s,s')}(y)=\sup_{\eta\in\Theta_0}\underbrace{\P_\eta
\left\{\widehat \Delta_j^{(s',s)}(U)\ge \widehat \Delta_j^{(s',s)}(u)\,\middle|\,U\in \Gamma_j^{(s,s')}(\p^\perp_\mathcal{W}y)\right\}}_{=:p(\eta)},
\end{align} where  
\begin{align*}
U&\sim N_2(\eta,\sigma^2I_2),\\ 
\widehat \Delta_j^{(s,s')}(U)&=(c_{j,s}^\top U)^2-(c_{j,s'}^\top U)^2,\\
\widehat \Delta_j^{(s,s')}(u)&=(c_{j,s}^\top u)^2-(c_{j,s'}^\top u)^2,\\
\Gamma_{j}^{(s,s')}(\p^\perp_\mathcal{W}y)&=\left\{u\in\mathbb R^2:
\B_j(y_u;x)=\B_j(y;x)\right\},\\
y_U&=\p_{\W_{s,s'}}^\perp y + A_{s,s'}U.
\end{align*}

\end{theorem}
\begin{proof}
    See Appendix~\ref{appB}.
\end{proof}

Theorem~\ref{thm:p_sel_validity} establishes that the proposed selective p-value controls the selective Type 1 error rate. In addition, it characterizes the space in which we conduct inference. Informally, we conduct inference using a two-dimensional Gaussian random vector $U$, obtained through a linear transformation of $Y,$ whose distribution is truncated to the region $\Gamma_{j}^{(s,s')}(\p^\perp_\mathcal{W}y),$ induced by the selection event. Thus, the conditional tail probability for each parameter value in the null parameter space can in principle be evaluated by integration, provided that the conditioning set $\Gamma_{j}^{(s,s')}(\p^\perp_\mathcal{W}y)$ can be characterized analytically. The following Proposition~\ref{prop:quadratic-conditioning} says that the corresponding selective region is an intersection of finitely many quadric regions, and thus may have nontrivial geometry. 

\begin{proposition}[Quadratic characterization of the conditioning set]
\label{prop:quadratic-conditioning}
$\Gamma_{j}^{(s,s')}(\p^\perp_\mathcal{W}y)$ defined in Theorem~\ref{thm:p_sel_validity} can be expressed as the intersection of $L$ quadratic regions:
\begin{equation}
\Gamma_{j}^{(s,s')}(\p^\perp_\mathcal{W}y)=\bigcap_{k=1}^{L}\left\{u\in\R^2:u^\top Q_k u+2b_k^\top u+c_k\le 0\right\},
\label{eq:quadratic-conditioning}
\end{equation}
where $Q_k\in\R^{2\times2}$ is symmetric,
$b_k\in\R^2$, and $c_k\in\R$. Computing these quadratic coefficients takes $O(nL)$ operations. Once these coefficients are available, membership of any $u\in\R^2$ in $\Gamma_{j}^{(s,s')}(\p^\perp_\mathcal{W}y)$ can be determined in $O(L)$ operations.
\end{proposition}

\begin{proof}
    See Appendix~\ref{appB}
\end{proof}

Since each constraint defining the conditioning set is a quadratic inequality from a gain comparison, the coeffcicients $Q_k,$ $b_k$ and $c_k$ in Proposition~\ref{prop:quadratic-conditioning} are obtained by substituting the decomposition $y_U$ of the response from Theorem~\ref{thm:p_sel_validity} into these inequalities and collecting the quadratic, linear, and constant terms in $U$. Together, Theorem~\ref{thm:p_sel_validity} and Proposition~\ref{prop:quadratic-conditioning} suggest that although the conditioning set is characterized by finitely many quadratic inequalities, analytical evaluation of the conditional tail probability is generally intractable. This motivates a simulation-based approach in which we generate realizations of $U$ and check whether they satisfy the quadratic inequalities defining the conditioning set.

Moreover, given Theorem~\ref{thm:pairwise-null}, the proposed selective test can be conducted based on the least favorable null $\eta_{\rm{LF}},$ in $\Theta_0$. Identifying this parameter, however, requires maximizing the conditional tail probability over the two-wedge null parameter space under the truncated Gaussian law induced by the selection event. Thus, the computational challenge is twofold: approximating the conditional tail probability at a given null parameter value and searching for the parameter value that maximizes this probability. To this end, we next propose a Monte Carlo algorithm for approximating the selective $p$-value. 

Although the boundary of $\Theta_0$ consists of two lines, it does not necessarily follow that the supremum is attained on the boundary. However, since the boundary corresponds to parameter values for which the expected gains are equal, it is natural to assume that at least one least favorable null parameter lies on $\partial\Theta_0$. Under this assumption, we restrict the search for the least favorable null parameter to the two boundary lines with suitable stopping and selection criteria. 

%%%%%%%%%%%%%%%%%%%%%%%%%%%%%%%%%%%%%%%%%%%%%%%%%%%
%%%%%%%%%%%%%%%%%%%%%%%%%%%%%%%%%%%%%%%%%%%%%%%%%%%
\section{Computing Pairwise Selective \texorpdfstring{$p$}{p}-Values}\label{sec:4}
%%%%%%%%%%%%%%%%%%%%%%%%%%%%%%%%%%%%%%%%%%%%%%%%%%%
%%%%%%%%%%%%%%%%%%%%%%%%%%%%%%%%%%%%%%%%%%%%%%%%%%%

Computing p-values for the test above must be done via MC sampling. Schematically, for a given null parameter value, we generate $B$ MC draws from the corresponding Gaussian distribution, check whether each draw satisfies the selection conditions \eqref{eq:quadratic-conditioning}, and estimate the conditional tail probability by the proportion of retained draws for which the test statistic is at least as large as its observed value.

A naive approach to this would be to construct a simulation at each potential point of in the null space, restricted to the two intesecting lines detailed above.  We can then find the point with the maximum p-value. To help stabilize the search, we can re-use MC samples by shifting them to correspond to different positions in $\Theta_0$, but even this will require re-computing the the branch-preservation conditions for each sample; see a formal statement of the approach in Appendix~\ref{appD}. By Proposition~\ref{prop:quadratic-conditioning}, this extra computational cost is on the order of $O(\zeta BL),$ where $\zeta$ the number of parameter values evaluated. Without an appropriate stopping criterion, $\zeta$ may become arbitrarily large, resulting in substantial computational cost. 

To improve computational efficiency, we employ importance sampling to reweight samples drawn from a reference Gaussian distribution at $\eta_0$. The key advantage of this approach is that, rather than shifting the MC samples as we move through the null parameter space, we keep the initially drawn samples of size $B$ fixed and account for changes in the Gaussian mean through important weights. Consequently, the inclusion of each samples needs checking only once, and the resulting indicators can be reused accross all null parameters. This eliminates the need to repeatedly evaluate the quadratic inequalities in \eqref{eq:quadratic-conditioning}, reducing the overall cost from $O(\zeta BL)$ to $O(BL + \zeta B).$

The following lemma formalizes this approach by introducing an importance-weighted estimator of the conditional tail probability.

\begin{lemma}
\label{lm:reweight}
    Fix $\eta,\eta_0\in \R^2$. Then $p(\eta)$ defined as in \eqref{eq:psel_eta} can be rewritten as
    \begin{align}
        \label{eq:reweight}
        p(\eta)=\frac{\E_{\eta_0}\left[\1\left\{\widehat \Delta_j^{(s,s')}(U)\ge \widehat \Delta_j^{(s,s')}(u)\right\}\1\left\{U\in \Gamma_{j}^{(s,s')}(\p^\perp_\mathcal{W}y)\right\}\exp{\{(\eta-\eta_0)^\top U/\sigma^2\}}\right]}{\E_{\eta_0}\left[\1\left\{U\in \Gamma_{j}^{(s,s')}(\p^\perp_\mathcal{W}y)\right\}\exp{\{(\eta-\eta_0)^\top U/\sigma^2\}}\right]}
    \end{align}
\end{lemma}
\begin{proof} 
See Appendix~\ref{appC}
\end{proof}

From Lemma~\ref{lm:reweight}, we obtain the following reweighted version of the estimator in \eqref{psel_est} 

\begin{align}\label{psel_est2}
    \Tilde{p}_{| A_{\eta_0}|} (\eta)
    =\sum_{b\in  A_{\eta_0}} \left[\1\left\{\widehat \Delta_j^{(s,s')}(u_0^{(b)})\ge \widehat \Delta_j^{(s,s')}(u)\right\}\frac{w_b(\eta)}{\sum_{b\in A_{\eta_0}}w_b(\eta)}\right]
    \xrightarrow{\text{a.s.}} p(\eta),
\end{align} as $|A_{\eta_0}|\to \infty$ where $A_{\eta_0}=\{b:u^{(b)}\in \Gamma_{j}^{(s,s')}(\p^\perp_\mathcal{W}y)\}$ for $b=1,\ldots, B$ and $w_b(\eta)=\exp{\{(\eta-\eta_0)\top u_0^{(b)}/\sigma^2\}}.$ The a.s. convergence follows from applications of LLN and CMT.

\begin{proposition}\label{prop:psel_est2}
    Let $|A_{\eta}|=N_B,$ and $\Tilde{p}_{N} (\eta)$ be given as in \eqref{psel_est2}. The following holds
    \begin{enumerate}[label=(\roman*)]
        \item $\E_{\eta_0} \left[\Tilde{p}_{N_B} (\eta)\right]\to p(\eta),$ 
        \item $ \frac 14 \ge \operatorname{Var}_{\eta_0}\left(\Tilde{p}_{N_B} (\eta)\right) \to 0,$
        \item Define $H(U)=\1\{\widehat \Delta_j^{(s,s')}(U)\ge \widehat \Delta_j^{(s,s')}(u)\},$ $
    I(U)=\1\{U\in \Gamma_j^{(s,s')}(\p_{\mathcal W}^\perp y)\},$ and $
    W_\eta(U)=\exp\{(\eta-\eta_0)^\top U/\sigma^2\}.$ Then \begin{align*}
    \sqrt{B}\left(\frac{\overline{H(U)I(U)W_\eta(U)}^B}{\overline{I(U)W_\eta(U)}^B}- p(\eta)\right)\xrightarrow{d} N(0,V_{\eta_0}(\eta)),
    \end{align*} where 
    \begin{align*}
        V_{\eta_0}(\eta)=\frac{\E_{\eta_0}\left[I(U)W^2_\eta(U)\left(H(U)-p(\eta)\right)^2\right]}{\left(\E_{\eta_0}\left[I(U)W_\eta(U)\right]\right)^2}.
    \end{align*}
    \item 
    \end{enumerate}
\end{proposition}
\begin{proof}
    See Appendix~\ref{appC}
\end{proof}

Proposition~\ref{prop:psel_est2} says that the estimator in \eqref{psel_est2} is asymtotically unbiased, its variance converges to $0,$ and its estimation error has a convergence rate  of $O_p(\sqrt{B})$. The last property provides an approximation to its MCSE using the plug-in estimator of $V_{\eta_0}(\eta)$
\begin{align}
    \widehat{\operatorname{MCSE}}_B(\eta)
    &=\sqrt{\frac{\widehat V_{\eta_0}(\eta)}{B}}\\
    &=\frac{\sqrt{\sum_{b=1}^BI(u^{(b)})W^2_\eta(u^{(b)})\left(H(u^{(b)})-\Tilde{p}_{N_B}(\eta)\right)^2}}{\sum_{b=1}^BI(u^{(b)})W_\eta(u^{(b)})}.
\end{align}

The reweighted estimator in \eqref{psel_est2} allows us to reuse both the reference samples and their branch-preservation indicators across null space $\Theta_0$. However, there are two things to consider. Firstly, we need to pick a good enough reference $\eta_0$ to sample from to avoid a low relative selection rate, namely $|\mathcal A_{\eta_0}|/B \ll 1,$ which may be the case if the branch-preservation event is rare. Secondly, observe that for each $b\in \mathcal{A}_{\eta_0}$   
\begin{align}\label{unbalanced_weight}
\frac{w_b(\eta)}{\sum_{b\in \mathcal A_{\eta_0}}w_b(\eta)}\to \begin{cases}
1, & b^\star=\arg\max_b (\eta-\eta_0)\top u_0^{(b)},\\
0, & \text{otherwise},
\end{cases}
\end{align}
as $||\eta-\eta_0||_2\to \infty,$ which implies $\Tilde p(\eta)\to \1\left\{\widehat \Delta_j^{(s,s')}(u_0^{(b^\star)})\ge \widehat \Delta_j^{(s,s')}(u)\right\}.$ The latter addresses imbalance weights and in particular, the limiting case can happen if we allow $\eta$ to get arbitrarily large relative to the reference parameter without additional constraints. 

To address the rare event problem, natural choices for the reference null parameter are the two closest points to the observed $u$ on the two lines defining $\Theta_0.$ To address the second problem, we introduce the \textit{effective sample size} (ESS) corresponding to a null parameter $\eta$

\begin{align}
    1\le\operatorname{ESS}(\eta)=  \frac{\left(\sum_{b=1}^{|\mathcal A_{\eta_0}|}w_b(\eta)\right)^2}{\sum_{b=1}^{|\mathcal A_{\eta_0}|} w_b^2(\eta)}\le |\mathcal A_{\eta_0}|.
\end{align}

Hence the \textit{relative effective sample size} at $\eta$, defined as $\operatorname{rESS}(\eta):=\operatorname{ESS}(\eta)/|\mathcal A_{\eta_0}|,$ and the maximum estimated MCSE threshold $\ee$ serve as  heuristic criteria for determining the stopping point and controlling the estimation precision, respectively. Starting from two reference null parameters, the search proceeds along four rays, subject to the prescribed minimum $\operatorname{rESS}$ threshold $\tau$ and maximum estimated MCSE threshold $\ee$. The procedure is summarized in Algorithm~\ref{alg:SNIS}. An extension of this approach to a search over an approximated bounded region is discussed in Appendix~\ref{appE}. 

%%%%%%%%%%%%%%%%%%%%%%%%%%%%%%%%%%%%%%%%%
%%%%%%%%%%%%%% ALGORITHM  %%%%%%%%%%%%%%
%%%%%%%%%%%%%%%%%%%%%%%%%%%%%%%%%%%%%%%%%
\begin{algorithm}[htbp]
\caption{Importance-Weighted Boundary Search}
\label{alg:SNIS}
\KwIn{number of M.C. draws $B$, $\operatorname{rESS}$ threshold $\tau,$ step size $d$, max MCSE $\ee$}
\KwOut{$\widehat p_{\rm sel}^{(s,s')}$ and $\widehat\eta_{\rm LF}$.}
Compute the constraints defining $\Gamma_{j}^{(s,s')}(\p^\perp_\mathcal{W}y)$\;
Compute the reference null parameters $\eta_1$ and $\eta_2$\;
Initialize $\mathcal C \gets \varnothing$\;
\For{$\eta_0\in\{\eta_1,\eta_2\}$}{
    Generate $z^{(1)},\ldots,z^{(B)} \overset{\mathrm{iid}}{\sim}N(\eta_0,I_2)$\;
    \For{$t\in\mathbb Z$}{
        Compute $\widetilde p_{N_B}(\eta)$ via \eqref{psel_est2} where $\eta=\eta_0+td$\;
        \If{$\operatorname{rESS}(\eta)\geq\tau$ and $\widehat{\operatorname{MCSE}}_B(\eta)\leq\ee$}{
            $\mathcal C\gets\mathcal C\cup\{\eta\}$\; 
        }
    }
}
$\widehat\eta_{\rm LF}\gets\operatorname{arg\,max}_{\eta\in\mathcal C}\widetilde p_{N_B}(\eta)$\;
$\widehat p_{\rm sel}^{(s,s')}\gets\widetilde p_{N_B}(\widehat\eta_{\rm LF})$\;
\Return{$(\widehat\eta_{\rm LF}, \widehat p_{\rm sel}^{(s,s')})$}\;
\end{algorithm}
%%%%%%%%%%%%%%%%%%%%%%%%%%%%%%%%%%%%%%%%%%%%%%%%%%%
%%%%%%%%%%%%%%%%%%%%%%%%%%%%%%%%%%%%%%%%%%%%%%%%%%%

%%%%%%%%%%%%%%%%%%%%%%%%%%%%%%%%%%%%%%%%%%%%%%%%%%%
%%%%%%%%%%%%%%%%%%%%%%%%%%%%%%%%%%%%%%%%%%%%%%%%%%%
\section{Approximating Confidence Sets For CART Splits}
\label{sec:5}
%%%%%%%%%%%%%%%%%%%%%%%%%%%%%%%%%%%%%%%%%%%%%%%%%%%
%%%%%%%%%%%%%%%%%%%%%%%%%%%%%%%%%%%%%%%%%%%%%%%%%%%

We can now use Algorithm~\ref{alg:SNIS} to approximate confidence sets for CART splits. Since CART constructs a tree recursively from the root, the construction of these confidence sets can be incorporated into the tree-growing process as a subroutine that performs pairwise selective tests between the selected split and its alternatives at each node. Given a significance level $\alpha$ at node $j,$ we define
\begin{align}
\phantomsection
\label{eq:CS}
\operatorname{CS}_j=\{s\in \S_j\setminus \{s^\star_j\}: \widehat p_{\rm sel}^{(s^\star_j,s)}\ge \alpha/(|\S_j|-1)\},
\end{align} 
where the Bonferroni correction is applied to account for the $|\S_j|-1$ pairwise comparisons. 

Note that the adjustment places equal significance weight accross all tests and therefore can be highly conservative (the level can be as small as $O(\alpha/pn)$). In addition, performing all pairwise tests can be computationally demanding. In practice, we represent uncertainty in CART splitting decisions in terms of two components: the choice of splitting feature and the stability of the selected cutpoint at the chosen feature. It is therefore natural to investigate these two sources of uncertainty separately by restricting $\S_j$ to smaller subsets. To this end, we introduce two types of restricted confidence sets that characterize uncertainty in the choice of splitting feature and cutpoint, respectively.

\subsection*{Competing-Feature Confidence Set:} 

Define
\[
\mathcal M_j
=\left\{(k,\widehat c): k\in \{1,\ldots, p\}\setminus \{k_j^\star\} \land  \widehat c = \arg\max_{c:(k,c)\in \S_j} g_{j,(k,c)}(y)\right\}.\]

Here $\mathcal M_j$ is the set of the best competing splits each corresponding an alternative splitting feature. For a prespecified $1\leq m\leq |\mathcal M_j|$, let $\mathcal M_j(m)$ denote the subset of $\mathcal M_j$ containing the $m$ splits with the largest observed gains.  The \textit{competing-feature confidence set} ($\operatorname{CFCS}$) at node $j$ is then  defined as

\[\operatorname{CFCS}_j(m)=\left\{s\in \mathcal M_j(m):\widehat p_{\rm sel}^{(s_j^\star,s)}\geq \frac{\alpha}{m}\right\}.\]

This construction identifies the competing features whose best observed splits are not rejected by the corresponding pairwise selective tests at significance level $\alpha/m.$

\subsection*{Cutpoint Confidence Set:} 

The cutpoint confidence set at node $j$ characterizes uncertainty of the location of the selected cutpoint, holding the selected splitting feature fixed at $k_j^\star.$ Since cutpoints may induce nearly identical partitions, it is practical to consider only those that induce meaningfully different partitions. We consider only quantile cutpoints below and above of the observed cutpoint. 

Denote the subsets of cutpoints below and above $c_j^\star$ respectively as 
\begin{align*}
    L_j&=\{c: (k_j^\star,c) \in \mathcal S_j \land  c < c^\star_j \},\\ 
    U_j&=\{c: (k_j^\star,c) \in \mathcal S_j \land c > c^\star_j\}.
\end{align*} 
Then we define the set of quantile cutpoints as
\begin{align*}
    \mathcal Q_j=\{q_\beta^\gamma: \beta\in \{0.25,0.5,0.75\},\ \gamma \in \{L_j, U_j\}\},
\end{align*} where $q_\beta^\gamma$ is the $\beta$ quantile cutpoint corresponding to the subset of cutpoints $\gamma.$

The cutpoint confidence set at node $j$ is defined as
\[\operatorname{CCS}_j=\left\{q\in \mathcal Q_j:\widehat p_{\rm sel}^{(s_j^\star,(k_j^\star,c))}\geq \frac\alpha 6\right\},\]

Together, these two approximate confidence sets provide a characterization of uncertainty in the selected split. Algorithm~\ref{alg:CS} summarizes the construction of these sets at each internal node of the observed CART tree.

%%%%%%%%%%%%%%%%%%%%%%%%%%%%%%%%%%%%%%%%
%%%%%%%%%%%%%% ALGORITHM %%%%%%%%%%%%%%
%%%%%%%%%%%%%%%%%%%%%%%%%%%%%%%%%%%%%%%%
\begin{algorithm}[htbp]
\caption{Approximating Confidence Sets At Node $j$ at Significance level $\alpha$}
\label{alg:CS}
\KwIn{Number of competing splits $m$}
\KwOut{$\operatorname{CFCS}_j(m)$ and $\operatorname{CCS}_j$}
Compute the ordered set of competing splits $\mathcal M_j$\;
Select the first $m$ splits in $\mathcal M_j$ to construct $\mathcal M_j(m)$\;
Construct the sets of lower and upper cutpoints $L_j$ and $U_j$\;
Construct the set of quantile cutpoints $\mathcal Q_j$\;
\For{$s\in\mathcal M_j(m)$}{
    \If{$\widehat p_{\rm sel}^{(s_j^\star,s)}
    \geq \alpha/m$}{
        $\operatorname{CFCS}_j(m)
        \gets \operatorname{CFCS}_j(m)\cup\{s\}$\;
    }
}

\For{$q\in \mathcal Q_j$}{
    \If{$\widehat p_{\rm sel}^{(s_j^\star,(k_j^\star,c))}
    \geq \alpha/6$}{
        $\operatorname{CCS}
        \gets \operatorname{CCS}_j\cup\{q\}$\;
    }
}
\Return{$\operatorname{CFCS}_j(m)$ and $\operatorname{CCS}_j$}\;
\end{algorithm}
%%%%%%%%%%%%%%%%%%%%%%%%%%%%%%%%%%%%%%%%%

%%%%%%%%%%%%%%%%%%%%%%%%%%%%%%%%%%%%%%%%%%%%%%%%%%%
%%%%%%%%%%%%%%%%%%%%%%%%%%%%%%%%%%%%%%%%%%%%%%%%%%%
\section{Simulation Studies}\label{sec:6}
%%%%%%%%%%%%%%%%%%%%%%%%%%%%%%%%%%%%%%%%%%%%%%%%%%%
%%%%%%%%%%%%%%%%%%%%%%%%%%%%%%%%%%%%%%%%%%%%%%%%%%%

%%%%%%%%%%%%%%%%%%%%%%%%%%%%%%%%%%%%%%%%%%%%%%%%%%%
\subsection*{Simulation 1: Conditional Power}
%%%%%%%%%%%%%%%%%%%%%%%%%%%%%%%%%%%%%%%%%%%%%%%%%%%

We consider a fixed balanced binary design $X\in\{0,1\}^{n\times p}$, where each of the $2^p$ possible predictor combinations occurs exactly $n/(2^p)$ times. Conditional on $X$, we generate $Y\mid X\sim N_n(\mu,\sigma^2 I_n),$ where $\mu_i=r\sum_{j=1}^{3}a_jX_{ij}.$ We fix the following parameters: $n=1000,$ $p=3,$ $\sigma=1,$ $a_1=10,$ and $a_3=3.$ 

To investigate the conditional power, $\widehat{\operatorname{Power}}_X,$ at node $2,$ we consider the empirical signal-to-noise ratio (SNR) given X, defined as
\begin{align}\label{eq:snr}
\operatorname{SNR}:=\frac{1}{n\sigma^2}\sum_{i=1}^n(\mu_i-\bar{\mu})^2=\frac{r^2(109+a_2^2)}{4}.
\end{align}

For any $a_2\in (3,6],$ the true splitting features at the root and its two child nodes (node $2$: $X_1$ and node $3$: $X_2$). We consider the following parameter settings: 
\begin{align*}
a_2&\in\{3.25,3.5,\ldots,5.75,6\},\\
\operatorname{SNR}&\in\{0.5,2.5,5,15,30\}.
\end{align*}

For each parameter setting, we generate $2000$ independent datasets and fit a regression tree of maximum depth $2$. For replications in which $X_1$ is selected as the root splitting feature, we perform the pairwise selective test at node $2$ using Algorithm~\ref{alg:SNIS}, with $B=10000$, $\operatorname{rESS}$ threshold $\tau=0.2$, estimated MCSE threshold $\ee=0.01$, and step size $d=1$. Let $\mathcal M$ denote the set of replications satisfying the root selection event, the conditional power at node $2$ can be estimated as
\begin{align}\label{eq:power_sim1}
    \widehat{\operatorname{Power}}_X=\frac{1}{|\mathcal M|}\sum_{m\in \mathcal M} \1\{\widehat p_{\rm sel, m}^{(s,s')}\le \alpha\},
\end{align} where $s=(2,0.5),$ $s'=(3,0.5)$ and $\alpha=0.05.$

\begin{figure}[htbp]
    \centering
    \begin{subfigure}[t]{0.49\textwidth}
        \centering
        \includegraphics[width=\linewidth]{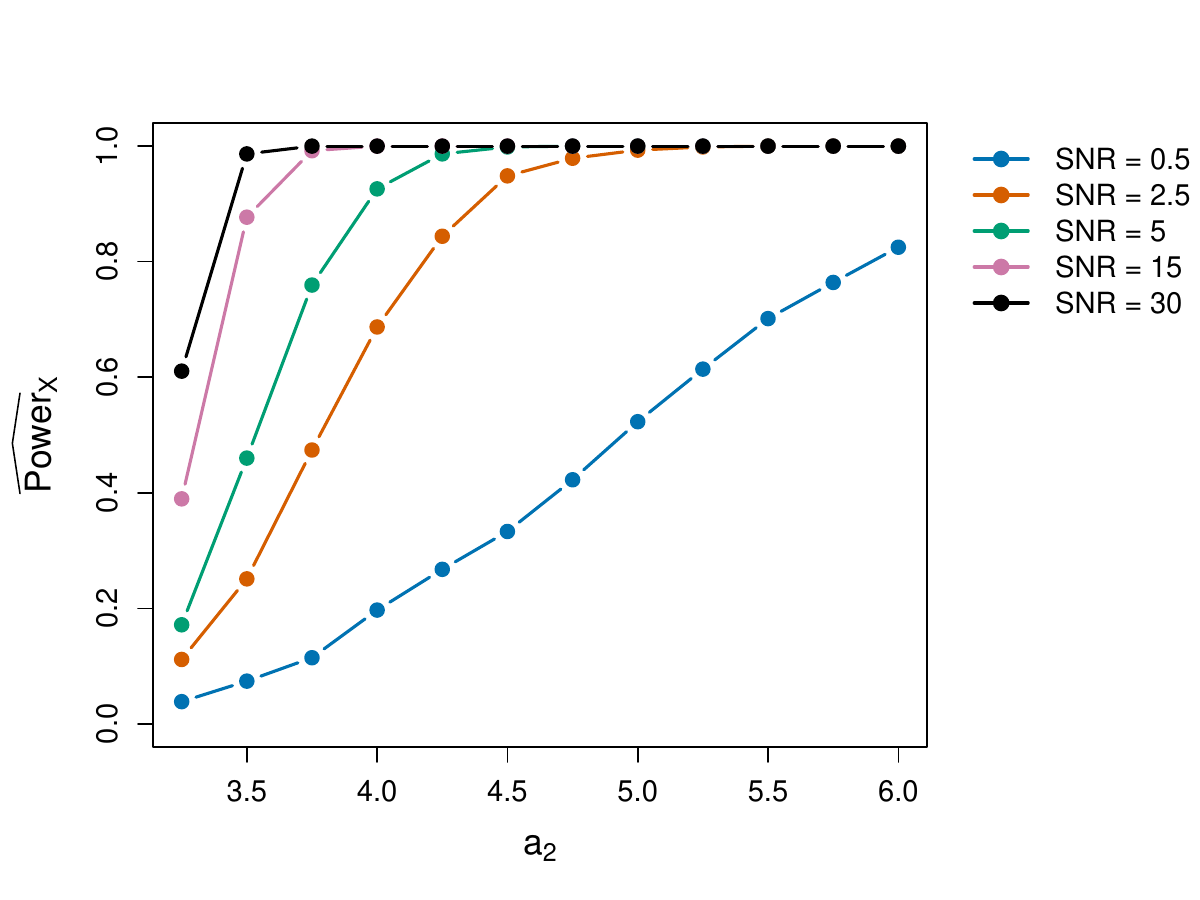}
        \caption{Importance sampling.}
        \label{fig:sim1_direct}
    \end{subfigure}
    \hfill
    \begin{subfigure}[t]{0.49\textwidth}
        \centering
        \includegraphics[width=\linewidth]{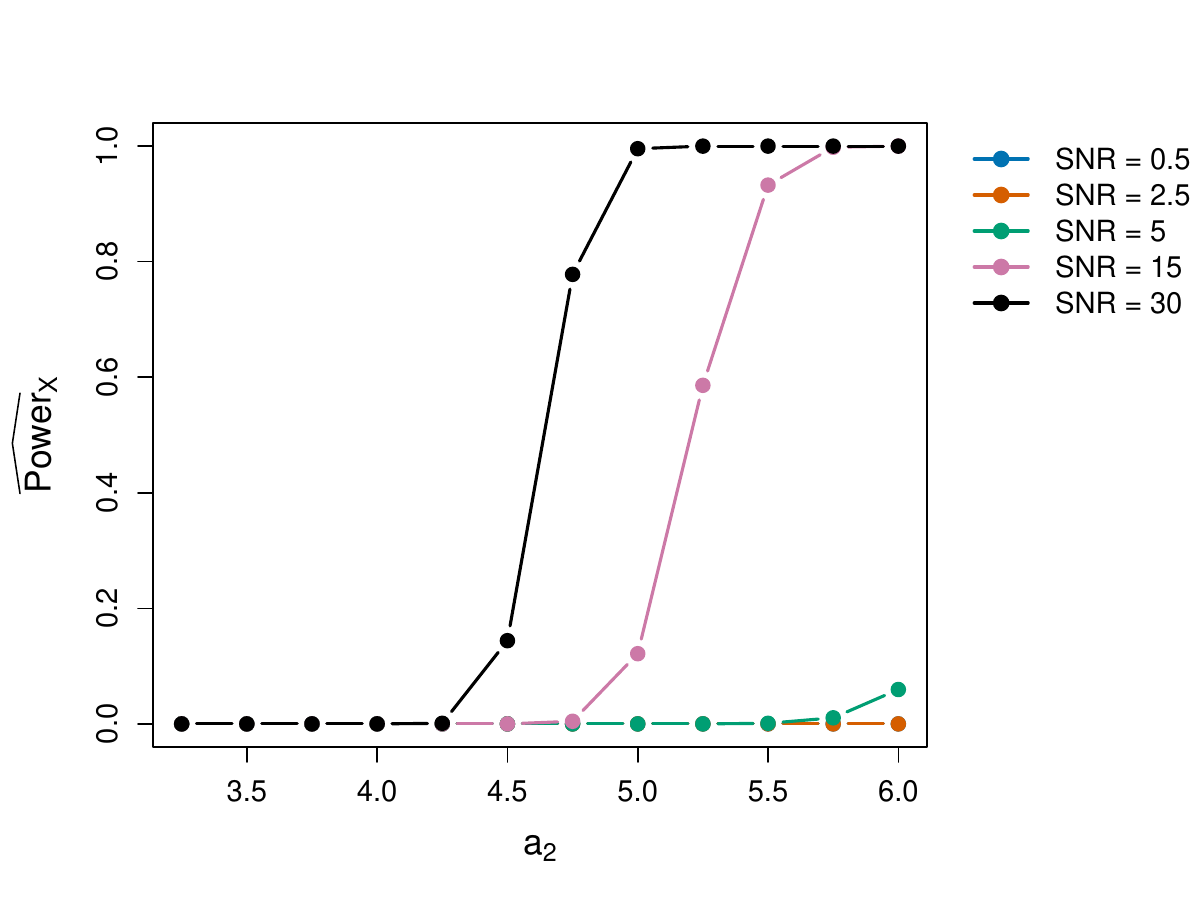}
        \caption{Direct MC sampling.}
        \label{fig:sim1_snis}
    \end{subfigure}
    \caption{Estimated conditional power at node $2$ using Algorithm~\ref{alg:SNIS} (left) and Algorithm~\ref{alg:direct_MC} (right).}
    \label{fig:sim1}
\end{figure}

We observe that the direct MC sampling exhibits substantially lower power than the importance sampling approach, particularly at lower and moderate SNR values. Moreoever, as discussed in Section~\ref{sec:4}, due to repeated evaluations of the branch-preservation condition, direct MC sampling approach has a higher computational cost. Thus, in this simulation study, the importance sampling approach is preferable in terms of both statistical power and computational efficiency. 

%%%%%%%%%%%%%%%%%%%%%%%%%%%%%%%%%%%%%%%%%%%%%%%%%%%
\subsection*{Simulation 2: Confidence Set Coverage}
%%%%%%%%%%%%%%%%%%%%%%%%%%%%%%%%%%%%%%%%%%%%%%%%%%%

We consider a fixed continuous design $X \in [0,1]^{n \times p}$, where $X_{ij} \overset{\mathrm{i.i.d.}}{\sim} \operatorname{Unif}(0,1)$. Conditional on $X$, we generate $Y \mid X \sim N_n(\mu,\sigma^2 I_n)$, where
\begin{align*}
\mu_i = r\big(&a_1\1\{X_{i1}<0.5\} \\ 
&+ a_2\1\{X_{i1}<0.5, X_{i2}<0.4\} \\ 
&+ a_3\1\{X_{i1}<0.5, X_{i2}<0.4, X_{i3}<0.6\}\big).
\end{align*}

We fix the following parameters: $n=1000$, $p=4$, $\sigma=1$,
$a_1=10$, $a_2=5$, and $a_3=2$. The scaling parameter $r$ is
chosen to attain the desired SNR according to the definition in \eqref{eq:snr}.
We consider the following SNR settings:
\[
\mathrm{SNR} \in \{0.5,1,2,5\}.
\]

For each SNR setting, we generate $500$ independent datasets and fit
a regression tree of maximum depth $3$. We investigate the empirical
coverage of the CSCS and CCS at levels $2$ and $3$, conditional on
approximate recovery of the preceding branch. Specifically, we require that each preceding split to select the true splitting feature and that the partitions induced by the observed and true cutpoints to differ by no more than $5\%$ of the observations at the corresponding node. 

\begin{figure}[htbp]
\centering
\includegraphics[width=0.8\textwidth]{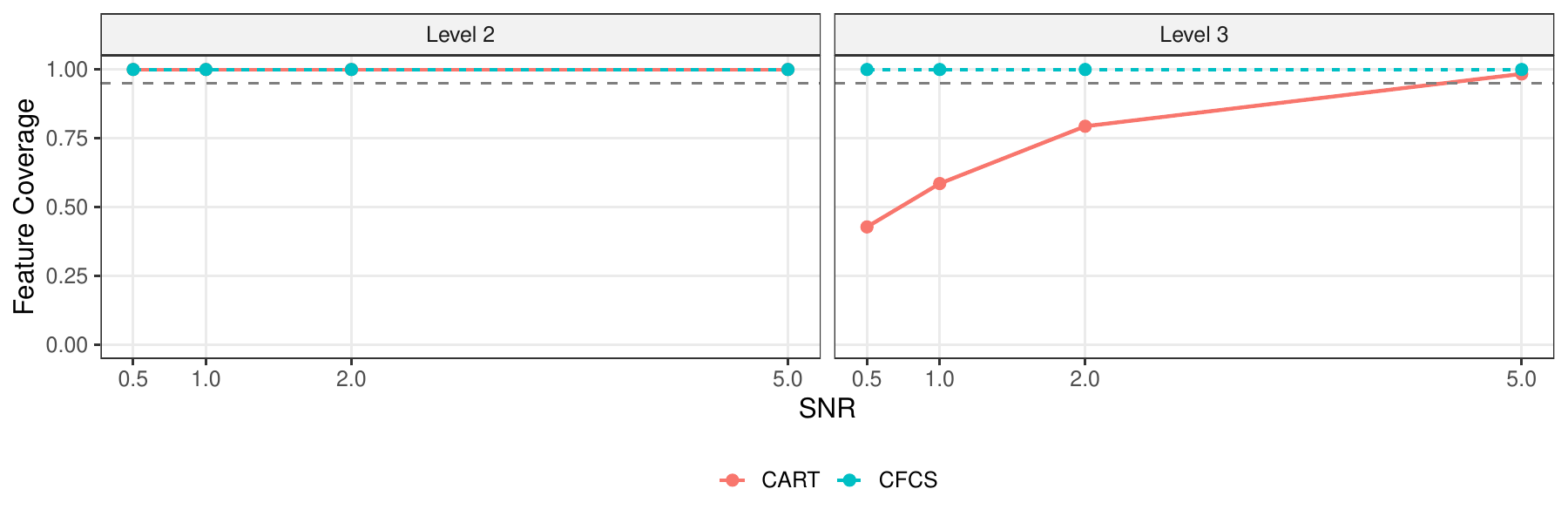}
\caption{Coverage of the true splitting feature by CART and the CFCS as a function of SNR at levels $2$ and $3$, conditional on approximate recovery of the branch in Simulation 2.}
\label{fig:CFCS_coverage}
\end{figure}

\begin{figure}[htbp]
\centering
\includegraphics[width=0.8\textwidth]{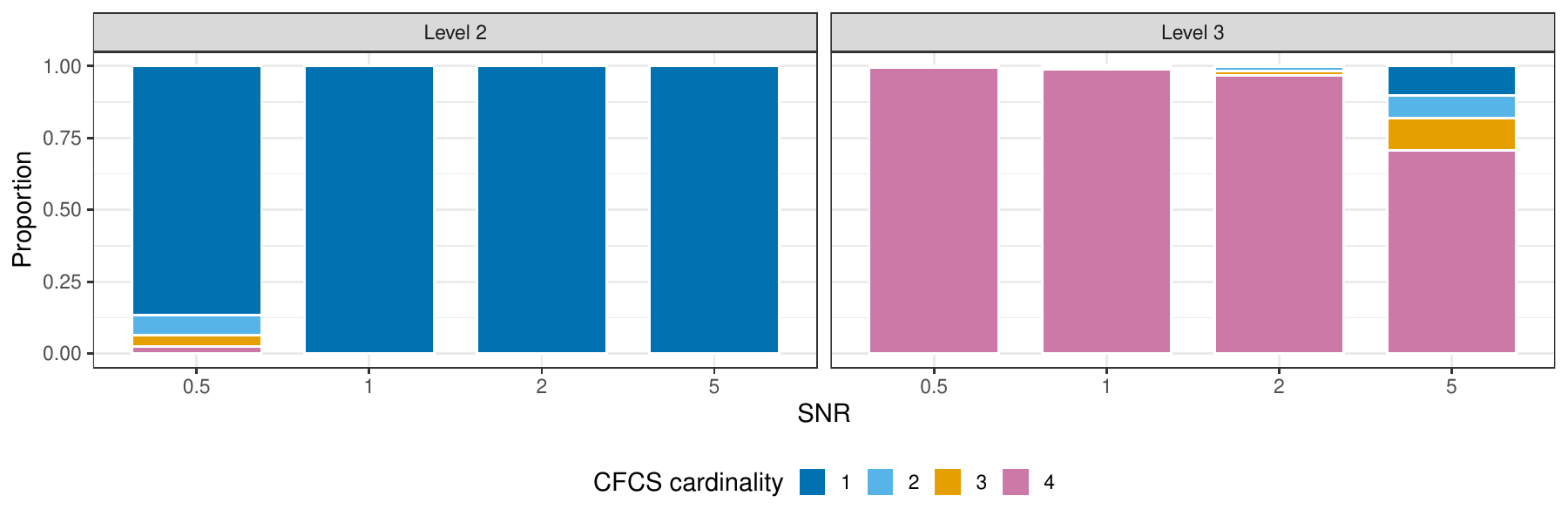}
\caption{Distribution of the cardinality of the approximate CFCS as a function of SNR at levels $2$ and $3$, conditional on approximate recovery of the branch in Simulation 2.}
\label{fig:CFCS_card}
\end{figure}

\begin{figure}[htbp]
\centering
\includegraphics[width=0.8\textwidth]{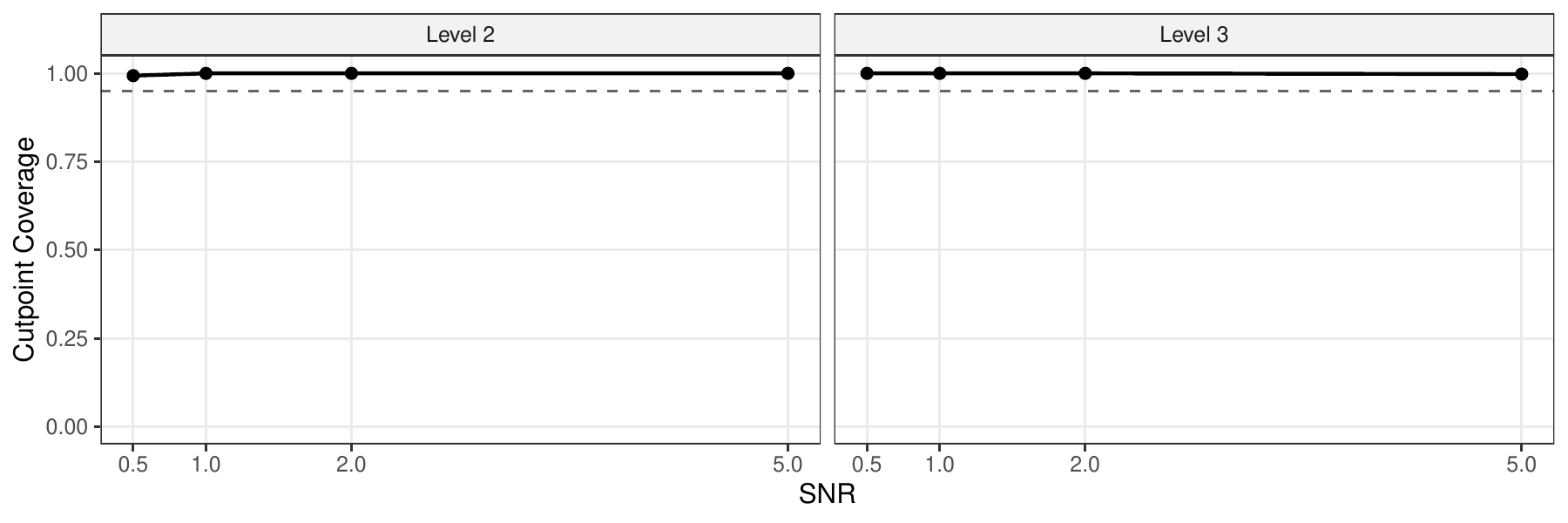}
\caption{Empirical approximate coverage of the true cutpoint by the interval spanned by the approximate CCS as a function of SNR at levels 2 and 3, conditional on approximate recovery of the branch and selection of the true splitting feature. Coverage is evaluated with a data partition discrepancy $5\%$ in Simulation 2.}
\label{fig:ccs_coverage}
\end{figure}

To assess the performance of the CFCS, we compare the proportion of replications in which CART selects the true splitting feature with the proportion in which the true feature is either selected by CART or included in the CSCS, conditional the root split being recovered and the results are presented in Figure~\ref{fig:CFCS_coverage}, and Figure~\ref{fig:CFCS_card}. Figure~\ref{fig:ccs_coverage} presents the result for the CCS as we evaluate the proportion of replications in which the interval spanned by the approximate CCS contains a cutpoint whose induced partition differs from the true partition by no more than $5\%$ of the observations at the node, conditional on the root split being recovered and also the true splitting feature being chosen. Both confidence sets are constructed at significance level $\alpha=0.05$.

The conservativeness of the proposed testing procedures is reflected in Figure~\ref{fig:CFCS_coverage} and Figure~\ref{fig:ccs_coverage}, which show that the CFCSs and CCSs achieve empirical coverage of close to $100\%,$ accross all SNR settings at both levels $2$ and $3.$ However, Figure~\ref{fig:CFCS_card} shows distinct patterns in CFCS cardinality between levels $2$ and $3.$ Notably, for the particular choice of coefficients specifying the tree, while we see a proportion of non-trivial CFCSs of at least $10\%$ at level $2$ and SNR $0.5$, there is a more noticeable proportion of non-trivial CFCSs, approximately $30\%$, at level $3$ when SNR reaches $5$. This suggests that, under stronger signal settings, our proposed methodology may yield informative confidence sets that capture uncertainty in CART splitting features across tree levels.

%%%%%%%%%%%%%%%%%%%%%%%%%%%%%%%%%%%%%%%%%%%%%%%%%%%
%%%%%%%%%%%%%%%%%%%%%%%%%%%%%%%%%%%%%%%%%%%%%%%%%%%
\section{Application to the Diamonds Dataset}\label{sec:7}
%%%%%%%%%%%%%%%%%%%%%%%%%%%%%%%%%%%%%%%%%%%%%%%%%%%
%%%%%%%%%%%%%%%%%%%%%%%%%%%%%%%%%%%%%%%%%%%%%%%%%%%

We illustrate the methodology developed in Section~\ref{sec:6} using the diamonds dataset in the R package \texttt{ggplot2}, which contains information on the prices and physical and quality features of 53940 diamonds. For our application, we restrict to only numerical features and a subset of $5000$ observations, and fit a regression tree to the data using the \texttt{rpart} package with \texttt{maxdepth = 3}. Summary statistics of the features are provided in Table~\ref{tab:diamonds}.

\begin{table}[htbp]
    \centering
    \small
    \begin{tabular}{lrrrr}
        \toprule
        feature & Mean & SD & Min & Max \\
        \midrule
        carat & 0.80  & 0.47 & 0.22  & 3.02 \\
        depth & 61.75 & 1.40 & 50.80 & 70.10 \\
        table & 57.46 & 2.24 & 51.00 & 79.00 \\
        $x$   & 5.73  & 1.12 & 0.00  & 9.11 \\
        $y$   & 5.73  & 1.12 & 0.00  & 9.02 \\
        $z$   & 3.54  & 0.70 & 0.00  & 5.91 \\
        \bottomrule
    \end{tabular}
    \caption{Summary statistics of the numerical features
    in the diamonds subset ($n=5000$).}
    \label{tab:diamonds}
\end{table}

\begin{figure}[htbp]
    \centering
    \includegraphics[
        width=\textwidth,
        clip
    ]{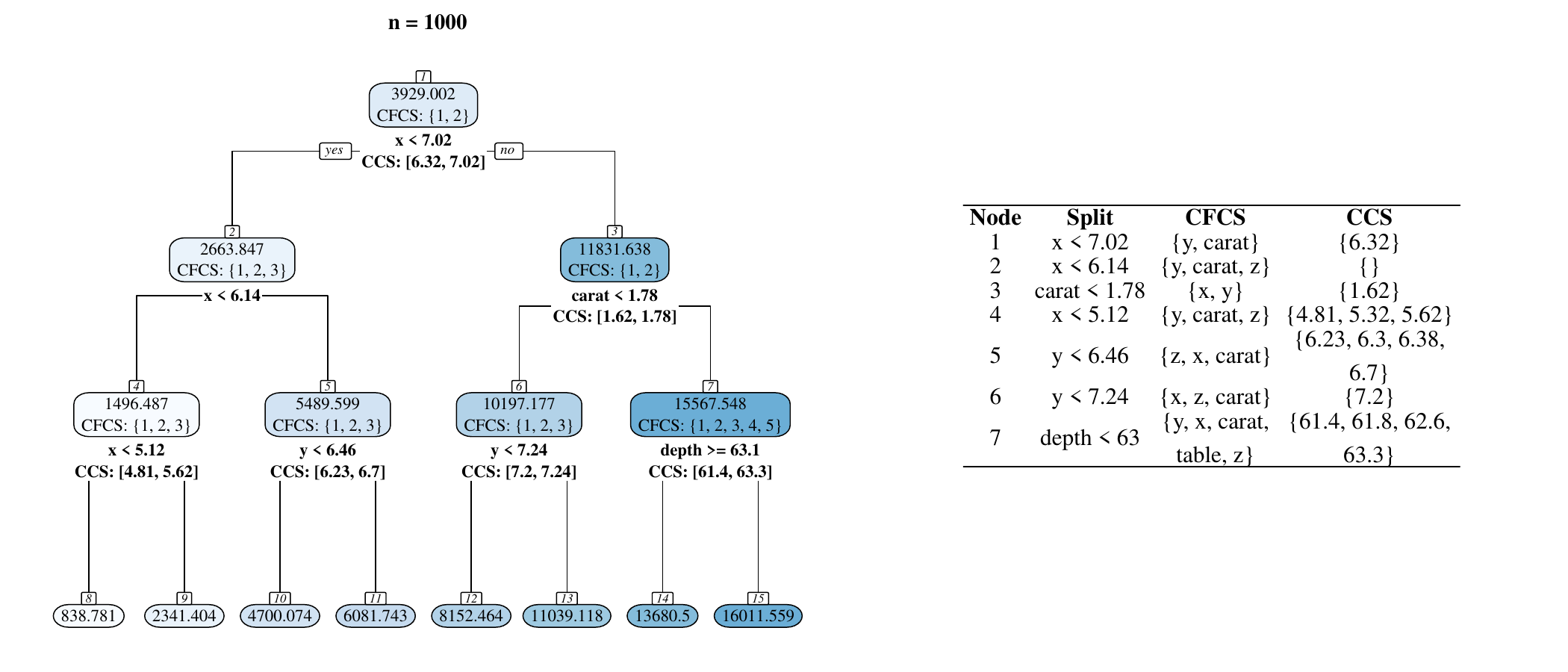}
    \captionsetup{font=small}
    \caption{Fitted CART with CFCSs and CCSs for $n=1000$.}
    \label{fig:n_1000}
\end{figure}

\begin{figure}[htbp]
    \centering
    \includegraphics[
        width=\textwidth, 
        clip
    ]{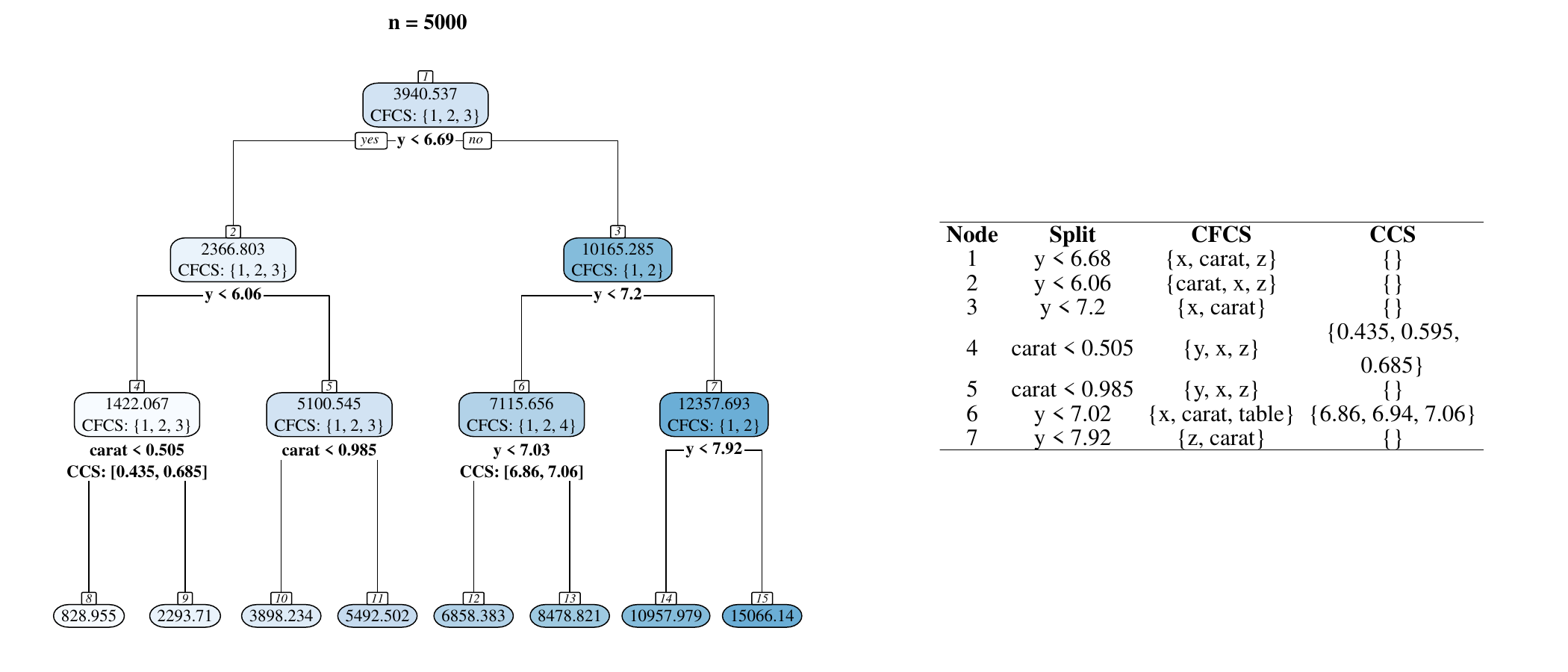}
    \captionsetup{font=small}
    \caption{Fitted CART with CFCSs and CCSs for $n=5000$.}
    \label{fig:n_5000}
\end{figure}

Since the error variance is unknown, we follow \citet{neufeld22} and use the plug-in estimate $\widehat \sigma = \sqrt{\operatorname{RSS}(\T_x)/(n-K)},$ where $\operatorname{RSS}(\T_x)$ is the residual sum of squares, and $K$ is the number of terminal nodes (leaves) of the fitted tree. At each internal node, we construct the $\operatorname{CSCS}$ and the $\operatorname{CCS}$ using Algorithm~\ref{alg:CS} at significance level $\alpha=0.05.$ For $\operatorname{CSCS}$, we consider \texttt{rpart} default number of competing splits which is $5$. Figure~\ref{fig:n_1000} and Figure~\ref{fig:n_5000} present the fitted regression trees with the corresponding confidence sets for sample sizes $n=1000$ and $n=5000$, respectively, where the smaller sample is a random subset of the larger. 

Comparing the two fitted trees and their summaries, we observe that the selected splitting feature in each tree belongs to the CFCS of the other tree at all corresponding internal nodes except node $7.$ This suggests a substantial agreement in feature selection despite differences in the seleted splits. Moreover, the CCSs for $n=1000$ generally contain more competing cutpoints than those for $n=5000.$ In particular, six of the seven internal nodes admit alternative cutpoints for $n=1000,$ compared with only two for $n=5000.$ These results suggest greater uncertainty in cutpoint selection for the smaller sample, consistent with the expectation that a larger sample provides stronger evidence for distinguishing competing cutpoints. 

%%%%%%%%%%%%%%%%%%%%%%%%%%%%%%%%%%%%%%%%%%%%%%%%%%%
%%%%%%%%%%%%%%%%%%%%%%%%%%%%%%%%%%%%%%%%%%%%%%%%%%%
\section{Discussion}\label{sec:8}
%%%%%%%%%%%%%%%%%%%%%%%%%%%%%%%%%%%%%%%%%%%%%%%%%%%
%%%%%%%%%%%%%%%%%%%%%%%%%%%%%%%%%%%%%%%%%%%%%%%%%%%

In this paper, we have developed a selective inference framework for quantifying uncertainty in CART splits. At the core of our methodology is a pairwise hypothesis test comparing the expected gains of two candidate splits, conditional on the preceding branch. Given the computational challenges of the inferential problem, our main algorithm utilizes a self-normalized importance sampling procedure for efficiently exploring the composite null parameter space and approximating the selective p-value. This approach allows us to represent uncertainty in regression tree structures hierarchically by reporting, alongside the fitted tree, sets of alternative splitting features and cutpoints within the selected feature that cannot be statistically distinguished from the observed splits. 

The proposed framework relies on the assumption of Gaussian errors with covariance matrix $\sigma^2 I_n$. An extension to Gaussian errors with a general positive definite covariance matrix is possible, for which a bounded-region search over the null parameter space is discussed in Appendix~\ref{appE}. One limitation of the proposed importance sampling procedure is its dependence on the choice of reference null parameters. Although the use of two reference distributions allows us to explore the four rays along the boundary of the null parameter space, a poor choice may yield importance weights concentrated on only a few draws. One possible extension is to perform a pre-search for reference parameters that yield sufficiently a large number of MC draws satisfying the branch-preservation condition but this may wind up incurring the computational cost comparable to that of direct MC sampling. Nevertheless, one benefit is that this associated cost is independent of the main procedure, providing flexibility to explore the null parameter space within a prespecified computational budget. 

In contrast to \citet{neufeld22} who condition on a coarser selection event, our framework conditions on the observed sequence of preceding splits, reflecting our interest in representing structural uncertainty hierarchically. Although conditioning on a finer event may leave less information available for inference and consequently reduce statistical power, especially at deeper levels of the tree, the choice of conditioning event is largely shaped by the inferential question of interest. Nevertheless, the results of Simulation Study $1$ in Section~\ref{sec:6} suggest that reasonable power can still be achieved at upper levels. 

An alternative way to address uncertainty in CART splitting decisions is to formulate the problem in terms of rank verification, as studied by \citet{hung19} for exponential families and \citet{goldwasser25} for feature importance rankings. It would be interesting to investigate whether similar ideas can be applied to the ranking of candidate splits according to their gains. Another perspective is to characterize uncertainty in the induced partitions rather than in the splitting decisions themselves. Different splitting features or cutpoints may induce nearly identical partitions, particularly when the features are highly correlated. Thus, uncertainty in the resulting split does not necessarily translate into uncertainty in the resulting partition. Measures of partition agreement, such as the Rand index \citep{rand71} and the adjusted Rand index \citep{hubert85}, may provide additional ways of characterizing structural uncertainty in regression trees.

An R implementation of the proposed methods, along with code to reproduce the simulation studies and data application, is available at \url{https://github.com/r-stran/treeCS}.

\section*{Appendix A. Proofs for Section 2}
\phantomsection\addcontentsline{toc}{section}{Appendix A. Proofs for Section 2}
\makeatletter
\def\@currentlabel{A}
\makeatother
\label{appA}

\subsection*{A.1 Proof of Lemma~\ref{lem1}}
\addcontentsline{toc}{subsection}{Proof of Lemma 1}

\begin{align*}
    \sum_{i:x_i \in R_{j,s}^L}
    \left\{y_i-\bar{y}_{j,s}^L\right\}^2
    &=
    \sum_{i:x_i \in R_{j,s}^L}
    \left\{y_i-\bar{y}_j+\bar{y}_j-\bar{y}_{j,s}^L\right\}^2\\
    &=
    \left\{
    \sum_{i:x_i \in R_{j,s}^L}
    \left\{y_i-\bar{y}_j\right\}^2
    \right\}
    -2n_{j,s}^L
    \left\{\bar{y}_j-\bar{y}_{j,s}^L\right\}^2
    +n_{j,s}^L
    \left\{\bar{y}_j-\bar{y}_{j,s}^L\right\}^2\\
    &=
    \sum_{i:x_i \in R_{j,s}^L}
    \left\{y_i-\bar{y}_j\right\}^2
    -n_{j,s}^L
    \left\{\bar{y}_j-\bar{y}_{j,s}^L\right\}^2,
    \\\\
    n_{j,s}^L
    \left\{\bar{y}_j-\bar{y}_{j,s}^L\right\}^2
    &=
    n_{j,s}^L
    \left\{
    \frac{
        n_{j,s}^L\bar{y}_{j,s}^L
        +n_{j,s}^R\bar{y}_{j,s}^R
    }{n_j}
    -\bar{y}_{j,s}^L
    \right\}^2\\
    &=
    \frac{n_{j,s}^L}{n_j^2}
    \left\{
        n_{j,s}^R\bar{y}_{j,s}^R
        -n_{j,s}^R\bar{y}_{j,s}^L
    \right\}^2\\
    &=
    \frac{n_{j,s}^L(n_{j,s}^R)^2}{n_j^2}
    \left\{
        \bar{y}_{j,s}^R-\bar{y}_{j,s}^L
    \right\}^2.
    \\
    \intertext{Similarly,}
    \sum_{i:x_i\in R_{j,s}^R}
    \left\{y_i-\bar y_{j,s}^R\right\}^2
    &=
    \sum_{i:x_i\in R_{j,s}^R}
    \left\{y_i-\bar y_j\right\}^2
    -n_{j,s}^R
    \left\{\bar y_j-\bar y_{j,s}^R\right\}^2,
    \\
    n_{j,s}^R
    \left\{\bar{y}_j-\bar{y}_{j,s}^R\right\}^2
    &=
    \frac{n_{j,s}^R(n_{j,s}^L)^2}{n_j^2}
    \left\{
        \bar{y}_{j,s}^R-\bar{y}_{j,s}^L
    \right\}^2.
\end{align*}

Thus, the gain as defined in~\eqref{eq:gain} for $s\in S_j$ can be rewritten as
\begin{align*}
    g_{j,s}
    &=
    n_{j,s}^L
    \left\{\bar{y}_j-\bar{y}_{j,s}^L\right\}^2
    +
    n_{j,s}^R
    \left\{\bar{y}_j-\bar{y}_{j,s}^R\right\}^2
    \\
    &=
    \frac{n_{j,s}^L(n_{j,s}^R)^2}{n_j^2}
    \left\{
        \bar{y}_{j,s}^R-\bar{y}_{j,s}^L
    \right\}^2
    +
    \frac{n_{j,s}^R(n_{j,s}^L)^2}{n_j^2}
    \left\{
        \bar{y}_{j,s}^R-\bar{y}_{j,s}^L
    \right\}^2
    \\
    &=
    \frac{n_{j,s}^L n_{j,s}^R}{n_j}
    \left\{
        \bar y_{j,s}^R-\bar y_{j,s}^L
    \right\}^2.
\end{align*}

\section*{Appendix B. Proofs for Section 3}
\addcontentsline{toc}{section}{Proofs for Section 3}
\makeatletter
\def\@currentlabel{B}
\makeatother
\label{appB}

\subsection*{B.1 Proof of Theorem~\ref{thm:pairwise-null}}
\addcontentsline{toc}{subsection}{Proof of Theorem 1}

Since $a_{j,s}\in\mathcal W_{s,s'},$ we have
$a_{j,s}=A_{s,s'}A_{s,s'}^\top a_{j,s}$.
Thus, 
\begin{align}
\label{eq:gain_U}
G_{j,s}(Y)=(a_{j,s}^\top Y)^2
=(a_{j,s}^\top A_{s,s'}A_{s,s'}^\top Y)^2=(c_{j,s}^\top U)^2,
\end{align}
and the same argument applies to $s'$. 

Also
\begin{align*}
    ||c_{j,s}||_2&=c_{j,s}^\top c_{j,s}\\
    &=a_{j,s}^\top A_{s,s'}A_{s,s'}^\top a_{j,s}\\
    &=a_{j,s}^\top a_{j,s}\\
    &=||a_{j,s}||_2\\
    &=1,
\end{align*}
and similarly
$||c_{j,s'}||_2=1$.

Using the fact that $A_{s,s'}^\top A_{s,s'}=I_2,$ we have
$U\sim N_2(A_{s,s'}^\top \mu,\sigma^2A_{s,s'}^\top A_{s,s'})=N_2(\eta,\sigma^2I_2)$. Hence,
$\E_\mu[G_{j,s}(Y)]
=(c_{j,s}^\top\eta)^2+\sigma^2||c_{j,s}||_2^2
=(c_{j,s}^\top\eta)^2+\sigma^2$.
The same holds for $s'$, so
$\mathbb E_\mu[\Delta_j(s',s)]
=(c_{j,s'}^\top\eta)^2-(c_{j,s}^\top\eta)^2.$

The two factors define distinct lines through the origin. Their product is nonpositive on two opposite closed wedges, whose boundary is the union of these lines.

\subsection*{B.2 Proof of Theorem~\ref{thm:p_sel_validity}}
\addcontentsline{toc}{subsection}{Proof of Theorem 2}

Denote $\e_j=\{\B_j(Y;x)=\B_j(y;x)\}$. Fix $\eta_0\in\Theta_0$ and $\alpha\in[0,1]$. It follows from the definition of $p_{\mathrm{sel}}^{(s,s')}$ that
\begin{align*}
&\P_{\eta_0}
\left(
p_{\rm{sel}}^{(s,s')}\leq\alpha
\,\middle|\,
\e_j,\p_{\W}^{\perp}Y=\p_{\W}^{\perp}y
\right)
\leq
\P_{\eta_0}
\left(
p_{\eta_0}^{(s,s')}\leq\alpha
\,\middle|\,
\e_j,\p_{\W}^{\perp}Y=\p_{\W}^{\perp}y
\right)
\leq\alpha.
\end{align*}

Applying LIE gives
\begin{align*}
\E_{\eta_0}
\left[
\1\left\{p_{\mathrm{sel}}^{(s,s')}\leq\alpha
\right\}\,\middle|\,\e_j
\right]=
\E_{\eta_0}
\left[
\mathbb P_{\eta_0}
\left(
p_{\mathrm{sel}}^{(s,s')}\leq\alpha
\,\middle|\,
\e_j,\p_{\W}^{\perp}Y=\p_{\W}^{\perp}y
\right)
\,\middle|\,\mathcal E_j
\right]\leq
\E_{\eta_0}
\left[
\alpha\,\middle|\,\e_j
\right]
=\alpha.
\end{align*}

Since $A_{s,s'}^\top \p_{\mathcal W}^{\perp}=0$, $\operatorname{cov}(U,\p_\mathcal{W}^\perp Y)=0$ and thus the jointly Gaussian vectors
$U$ and
$\p_{\mathcal W}^{\perp}Y$ are independent. 

\begin{align*}
    p_{\rm sel}^{(s,s')}(y)
&=\sup_{\eta\in\Theta_0}\P_\eta
\left\{
G_{j,s'}(Y)-G_{j,s}(Y)\geq g_{j,s}(y)-g_{j,s}(y)\,\middle|\,\B_j(Y;x)=\B_j(y;x),\p_{\mathcal W}^{\perp}Y=\p_{\mathcal W}^{\perp}y\right\}\\
&=\sup_{\eta\in\Theta_0}\P_\eta
\left\{(c_{j,s'}^\top U)^2-(c_{j,s}^\top U)^2\geq (c_{j,s'}^\top u)^2- (c_{j,s}^\top u)^2\,\middle|\,\B_j(Y;x)=\B_j(y;x),\p_{\mathcal W}^{\perp}Y=\p_{\mathcal W}^{\perp}y\right\}\\
&=\sup_{\eta\in\Theta_0}\P_\eta
\left\{\widehat \Delta_j^{(s,s')}(U)\ge \widehat \Delta_j^{(s,s')}(u)\,\middle|\,\B_j(\p^\perp_\mathcal{W}y+A_{s,s'}U;x)=\B_j(y;x)\right\}\\
&=\sup_{\eta\in\Theta_0}\P_\eta
\left\{\widehat \Delta_j^{(s,s')}(U)\ge \widehat \Delta_j^{(s,s')}(u)\,\middle|\,U\in \Gamma_{j}^{(s,s')}(\p^\perp_\mathcal{W}y)\right\}.
\end{align*}

\subsection*{B.3 Proof of Proposition~\ref{prop:quadratic-conditioning}}
\addcontentsline{toc}{subsection}{Proof of Proposition 1}

Let $\mathcal A_j=\{1,\ldots, j-1\}$ denote the set of ancestor nodes of $j$, and let $s_\tau^\star$ be the observed gain-maximizing split at
ancestor $\tau$. Preserving the observed branch requires
$G_{\tau,t}(y_u)-G_{\tau,s_\tau^\star}(y_u)\leq 0$
for every $\tau\in\mathcal A_j$ and
$t\in\mathcal S_\tau\setminus\{s_\tau^\star\}$.

From Lemma~\ref{lem1} and Theorem~\ref{thm:p_sel_validity}, $g_{\tau,t}(y_u)=y_u^\top M_{\tau,t}y_u$.
Define $D_{\tau,t}=M_{\tau,t}-M_{\tau,s_\tau^\star},$ and $r=\p_{\mathcal W}^{\perp}y.$
Substituting $y_u=r+A_{s,s'}u$ gives
\begin{align*}
g_{\tau,t}(y_u)-g_{\tau,s_\tau^\star}(y_u)
&=(r+A_{s,s'}u)^\top D_{\tau,t}(r+A_{s,s'}u)\\
&=r^\top D_{\tau,t}r
+r^\top D_{\tau,t}A_{s,s'}u\\
&\quad
+u^\top A_{s,s'}^\top D_{\tau,t}r
+u^\top A_{s,s'}^\top D_{\tau,t}A_{s,s'}u\\
&=u^\top A_{s,s'}^\top D_{\tau,t}A_{s,s'}u
+2u^\top A_{s,s'}^\top D_{\tau,t}r
+r^\top D_{\tau,t}r\\
&=u^\top H_{\tau,t}u+b_{\tau,t}^\top u+d_{\tau,t},
\end{align*}
where
\[
H_{\tau,t}=A_{s,s'}^\top D_{\tau,t}A_{s,s'},\qquad
b_{\tau,t}=2A_{s,s'}^\top D_{\tau,t}r,\qquad
d_{\tau,t}=r^\top D_{\tau,t}r.
\]

Therefore,
\begin{equation}
\Gamma_{j}^{(s,s')}(r)=
\bigcap_{\tau\in\mathcal A_j}
\bigcap_{t\in\S_\tau\setminus\{s_\tau^\star\}}
\left\{
u:u^\top H_{\tau,t}u+b_{\tau,t}^\top u+d_{\tau,t}\leq0
\right\},
\label{eq:pairwise-quadratic-region}
\end{equation}
and there are $L=\sum_{\tau\in \mathcal A_j}(|\S_\tau|-1)$ quadratic inequalities defining $\Gamma_{j}^{(s,s')}(r).$ 

Note that from Lemma~\ref{lem1}, we can write $D_{\tau,t}
=a_{\tau,t}a_{\tau,t}^\top-a_{\tau,s_\tau^\star}a_{\tau,s_\tau^\star}^\top.$ Defining $c_{\tau,t}=A_{s,s'}^\top a_{\tau,t}\in\mathbb R^2$ and $e_{\tau,t}=a_{\tau,t}^\top r\in\mathbb R$, the coefficients can be rewritten as
\begin{align*}
H_{\tau,t}=c_{\tau,t}c_{\tau,t}^\top
-c_{\tau,s_\tau^\star}c_{\tau,s_\tau^\star}^\top,\quad b_{\tau,t}
=2\left(
e_{\tau,t}c_{\tau,t}
-e_{\tau,s_\tau^\star}c_{\tau,s_\tau^\star}
\right),\quad 
d_{\tau,t}
=e_{\tau,t}^2-e_{\tau,s_\tau^\star}^2.
\end{align*}

For each candidate split $t$, computing $c_{\tau,t}$ and $e_{\tau,t}$ takes $O(n)$ operations. Forming the quadratic coefficients from these quantities takes $O(1)$. The cost per constraint takes $O(n).$ Therefore, for $L$ constraints, the total cost is $O(nL).$

\section*{Appendix C. Proofs for Section 5}
\addcontentsline{toc}{section}{Proofs for Section 5}
\makeatletter
\def\@currentlabel{C}
\makeatother
\phantomsection
\label{appC}

\subsection*{C.1 Proof of Lemma~\ref{lm:reweight}}
\addcontentsline{toc}{subsection}{Proof of Lemma 2}

By the definition of conditional probability, \eqref{psel} can be rewritten as
\begin{align}
p(\eta)&=
\frac{\E_\eta\left[\1\left\{\widehat\Delta_j^{(s,s')}(U)\ge\widehat\Delta_j^{(s,s')}(u)
\right\}\1\left\{U\in\Gamma_{j}^{(s,s')}(\p^\perp_\mathcal{W}y)\right\}\right]
}{\E_\eta\left[\1\left\{U\in\Gamma_{j}^{(s,s')}(\p^\perp_\mathcal{W}y)\right\}\right]}\\
&=\frac{\E_{\eta_0}\left[\1\left\{
\widehat\Delta_j^{(s,s')}(U)\geq\widehat\Delta_j^{(s,s')}(u)\right\}\1\left\{U\in\Gamma_{j}^{(s,s')}(\p^\perp_\mathcal{W}y)\right\}\frac{f_\eta(U)}{f_{\eta_0}(U)}\right]}{\E_{\eta_0}\left[
\1\left\{U\in\Gamma_{j}^{(s,s')}(\p^\perp_\mathcal{W}y)\right\}\frac{f_\eta(U)}{f_{\eta_0}(U)}\right]}.
\label{eq:reweigh}
\end{align}

Equation~\eqref{eq:reweigh} holds since $\P_\eta\ll\P_{\eta_0}$. On the other hand,
\begin{align}
\frac{f_\eta(u)}{f_{\eta_0}(u)}=\frac
{\exp\left\{-\frac{||u-\eta||^2}{2\sigma^2}\right\}}
{\exp\left\{-\frac{||u-\eta_0||^2}{2\sigma^2}\right\}}=\exp\left\{\frac{(\eta-\eta_0)^\top u}{\sigma^2}\right\}
\exp\left\{-\frac{||\eta||^2-||\eta_0||^2}{2\sigma^2}\right\}.
\label{eq:ratio}
\end{align}

The result follows by substituting \eqref{eq:ratio} into \eqref{eq:reweigh}.

\subsection*{C.2 Proof of Proposition~\ref{prop:psel_est2}}
\addcontentsline{toc}{subsection}{Proof of Theorem 3}

Observe that $|\Tilde{p}_N (\eta)-p(\eta)|^r\le 1$ for all  $r>0$ and thus applications of DCT yield $\operatorname{Bias}_{\eta_0}\Tilde{p}_N (\eta)\to 0,$ which is (i), and $\operatorname{MSE}_{\eta_0}\Tilde{p}_N (\eta)\to 0$. And together they imply the LHS of (ii). It is straightforward to show the upper bound in (ii).

Rewrite \eqref{eq:reweight} from Lemma~\ref{lm:reweight} as 
\begin{align}\label{rewrite}
    p(\eta)=\frac{\E_{\eta_0}\left[H(U)I(U)W_\eta(U)\right]}{\E_{\eta_0}\left[I(U)W_\eta(U)\right]}=:\frac{\pi_1}{\pi_2}.
\end{align}

Let $Z_1=HIW_\eta,$ and $Z_2=IW_\eta.$ An application of multivariate CLT yields
\begin{align}\label{clt}
    \sqrt{B}\left[\begin{pmatrix}
        \overline{Z_1}^B\\ \overline{Z_2}^B
    \end{pmatrix}-\begin{pmatrix}
        \pi_1\\ \pi_2
    \end{pmatrix}\right]\xrightarrow{d} N_2(0,\Sigma),
\end{align} where \[\Sigma=\begin{pmatrix}
    \operatorname{Var}_{\eta_0}(Z_1) & \operatorname{Cov}_{\eta_0}(Z_1,Z_2) \\
    \operatorname{Cov}_{\eta_0}(Z_1,Z_2) & \operatorname{Var}_{\eta_0}(Z_2)
\end{pmatrix}.\]

Consider the function $g:\R\times \R\setminus \{0\}\to \R$ such that $g(x,y)=x/y,$ with $\nabla g(x,y)=(1/y, -x/y^2)^\top.$ An application of multivariate delta method yields
\begin{align}\label{delta}
    \sqrt{B}\left(\frac{\overline{Z_1}^B}{\overline{Z_2}^B}- p(\eta)\right)\xrightarrow{d} N(0,V_{\eta_0}(\eta)),
\end{align} where \begin{align*}
    V_{\eta_0}(\eta)&=\nabla g(\pi_1,\pi_2)^\top \Sigma \nabla g(\pi_1,\pi_2)\\ &=\frac{1}{\pi_2^2}\begin{pmatrix}
        1 \\
        -p(\eta)
    \end{pmatrix}^\top\Sigma \begin{pmatrix}
        1 \\
        -p(\eta)
    \end{pmatrix}\\
    &=\frac{1}{\pi_2^2}\left[\operatorname{Var}_{\eta_0}(Z_1)-2p(\eta)\operatorname{Cov}_{\eta_0}(Z_1,Z_2)+p(\eta)^2\operatorname{Var}_{\eta_0}(Z_2)\right]\\
    &=\frac{\operatorname{Var}_{\eta_0}\left[Z_1-p(\eta)Z_2\right]}{\pi_2^2},\\
    &=\frac{\E_{\eta_0}\left[(Z_1-p(\eta)Z_2)^2\right]}{\pi_2^2}.
\end{align*} The last equality holds since $\pi_1-p(\eta)\pi_2=0$ from \eqref{rewrite}, the result follows from using the fact that $I(U)^2=I(U).$

%%%%%%%%%%%%%%%%%%%%%%%%%%%%%%%%%%%%%%%%%%%%%%%%%%%
%%%%%%%%%%%%%%%%%%%%%%%%%%%%%%%%%%%%%%%%%%%%%%%%%%%
\section*{Appendix D. Computing Pairwise Selective \texorpdfstring{$p$}{p}-Values via Direct Monte Carlo Sampling}
\addcontentsline{toc}{section}{Computing Pairwise Selective \texorpdfstring{$p$}{p}-Values via Direct Monte Carlo Sampling}
\makeatletter
\def\@currentlabel{D}
\makeatother
\label{appD}
%%%%%%%%%%%%%%%%%%%%%%%%%%%%%%%%%%%%%%%%%%%%%%%%%%%
%%%%%%%%%%%%%%%%%%%%%%%%%%%%%%%%%%%%%%%%%%%%%%%%%%%

Let $d_\pm:=c_{j,s'}\pm c_{j,s},$ and $
L_\pm:=\{\eta\in\mathbb R^2:d_\pm^\top\eta=0\},$
so that $\partial\Theta_0=L_+\cup L_-$. For $*\in\{\pm\}$, let $v_*$ be a unit vector spanning $L_*$. Then every $\eta$ in  $\partial \Theta_0$ has the form 
\begin{align}
    \eta=t v_*, \text{ for } t\in \R, \text{ and } *\in \{\pm\}
    \label{v_star}
\end{align} 

Hence, the selective $p$-value in Theorem~\ref{thm:p_sel_validity} reduces to
\begin{align}
p_{\rm sel}^{(s,s')}(y)=\max_{*\in\{\pm\}}\sup_{t\in\mathbb R}\underbrace{\P_{tv_*}
\left\{\widehat \Delta_j^{(s,s')}(U)\ge \widehat \Delta_j^{(s,s')}(u)\,\middle|\,U\in \Gamma_{j}^{(s,s')}(\p^\perp_\mathcal{W}y)\right\}}_{=:p(tv_*)}
\label{psel}
\end{align}

The estimator for $p(tv_*)$ using direct MC sampling is 
\begin{align}\label{psel_est}
    \widehat{p}_{|A_{tv_\star}|}(tv_*)
    =\frac{1}{| A_{tv_\star}|}\sum_{b\in  A_{tv_\star}} \1\left\{\widehat \Delta_j^{(s,s')}(u^{(b)})\ge \widehat \Delta_j^{(s,s')}(u)\right\}
    \xrightarrow{\text{a.s.}} p(tv_*), 
\end{align} as $|A_{tv_\star}|\to \infty$ where $A_{tv_\star}=\{b:u^{(b)}\in \Gamma_{j}^{(s,s')}(\p^\perp_\mathcal{W}y)\}$ for $b=1,\ldots, B$ and the a.s. convergence follows from SLLN and CMT.

From Proposition~\ref{prop:quadratic-conditioning}, we first compute the constraints defining $\Gamma_{j}^{(s,s')}(\p^\perp_\mathcal{W}y)$ and reuse them for all Monte Carlo draws. Moreover, since the distributions differ only in their means, instead of drawing fresh samples for each $t,$ we generate a reference sample $z^{(1)},\ldots,z^{(B)}\overset{\mathrm{iid}}{\sim}N(0,I_2)$ once and reuse it by translating them via the corresponding means, i.e. for each $t$, we set $u^{(b)}=tv_*+\sigma z^{(b)}$. 

Since the lines are unbounded i.e. $t\to \infty,$ we impose a stopping criterion based on the \textit{acceptance rate} corresponding to the sample at the null parameter $\eta$, which is $\rho_\eta:=|\mathcal A_{tv_\star}|/B.$ To have a reliable estimate of the selective $p$-value, we can impose a conservative lower bound 
\begin{align}
    \rho_\eta\ge \frac{1}{4B\ee^2},
\end{align} where $\ee>0$ is the desired maximum MCSE. Given specified $B,\ee$ and step size $d$, this approach is implemented in Algorithm~\ref{alg:direct_MC}. 

%%%%%%%%%%%%%%%%%%%%%%%%%%%%%%%%%%%%%%%%%
%%%%%%%%%%%%%% ALGORITHM %%%%%%%%%%%%%%
%%%%%%%%%%%%%%%%%%%%%%%%%%%%%%%%%%%%%%%%%
\begin{algorithm}[htbp]
\caption{Direct Monte Carlo Boundary Search}
\label{alg:direct_MC}
\KwIn{number of M.C. draws $B$, max MCSE $\ee$, step size $d$.}
\KwOut{$\widehat p_{\rm sel}^{(s,s')}$ and $\widehat\eta_{\rm LF}$.}
Compute the constraints defining $\Gamma_{j}^{(s,s')}(\p^\perp_\mathcal{W}y)$ and $\xi\gets1/4B\ee^2$\;
Generate $z^{(1)},\ldots,z^{(B)}\overset{\mathrm{iid}}{\sim}N(0,I_2)$\;
\For{$v\in\{v_-,v_+\}$}{
    \For{$*\in\{\pm\}$}{
    Set $t \gets 0$, and $\rho \gets \xi$\;
    \While{$\rho \ge \xi$}{
        $\eta\gets (t * d)v$\;
        $u_\eta^{(b)}\gets\eta+\sigma z^{(b)}$,\quad 
        $b=1,\ldots,B$\;
        Compute $\widehat p(\eta)$ using
        \eqref{psel_est}\;
        Update $\rho$
        }
    }
}
$\widehat\eta_{\rm LF} \gets\operatorname{argmax}_{\eta}\widehat p(\eta)$,\quad $\widehat p_{\rm sel}^{(s,s')}
\gets\widehat p(\widehat\eta_{\rm LF})$\;
\Return{$(\widehat\eta_{\rm LF},\widehat p_{\rm sel}^{(s,s')})$}\;
\end{algorithm}
%%%%%%%%%%%%%%%%%%%%%%%%%%%%%%%%%%%%%%%%%%%%%%%%%%%%%%%%%%%%%%%%%%%%%%%%%%%%%%%%%%

\section*{Appendix E. Pairwise Selective Inference With Positive Definite Covariance}
\addcontentsline{toc}{section}{Pairwise Selective Inference With Positive Definite Covariance}
\makeatletter
\def\@currentlabel{E}
\makeatother
\label{appE}

Consider $Y\sim N_n(\mu,\Sigma),$ where $\Sigma \succ 0$ is known. In this setting, the pairwise null does hypothesis does not yield convenient geometric structure as in Theorem~\ref{thm:pairwise-null}. Although the problem remains a 2D problem, restricting the search to the boundary does not provide a computational advantage.

\begin{theorem} 
    Under the same setup as in Theorem~\ref{thm:pairwise-null}, the null hypothesis $H_0(s,s'):\E_\mu[\Delta_j(s',s)]\leq 0$
is equivalent to $\eta\in\Theta_0'$, where
\[\Theta_0'=\left\{\eta\in\mathbb R^2:
(c_{j,s'}^\top\eta)^2-(c_{j,s}^\top\eta)^2\leq \gamma
\right\},\] where $c_{j,s}=A_{s,s'}^\top a_{j,s},$ $c_{j,s'}=A_{s,s'}^\top a_{j,s'}$ with $||c_{j,s}||_2=||c_{j,s'}||_2=1,$ and $\gamma=c_{j,s}^\top \Sigma c_{j,s}-c_{j,s'}^\top \Sigma c_{j,s'}$. 
\end{theorem}

\begin{proof}
    From the proof of Theorem~\ref{thm:pairwise-null} in Appendix~\ref{appB}, 
    \begin{align*}
        \E_\mu[\Delta_j(s',s)]&=(c_{j,s'}^{\top}\eta)^2-(c_{j,s}^{\top}\eta)^2+c_{j,s'}^\top \Sigma c_{j,s'}-c_{j,s}^\top \Sigma c_{j,s}=(c_{j,s'}^{\top}\eta)^2-(c_{j,s}^{\top}\eta)^2-\gamma.
    \end{align*}
\end{proof}

\begin{figure}[htbp]
\centering
\begin{tikzpicture}[scale=0.5]
% Clip drawing to plotting window
\clip (-3.2,-3.2) rectangle (3.2,3.2);
% Shade null region
\fill[blue!15]
    plot[domain=-3.2:3.2, samples=200]
        ({sqrt(1+\x*\x)}, {\x})
    -- (3.2,3.2)
    -- (-3.2,3.2)
    -- plot[domain=3.2:-3.2, samples=200]
        ({-sqrt(1+\x*\x)}, {\x})
    -- (-3.2,-3.2)
    -- (3.2,-3.2)
    -- cycle;

% Coordinate axes
\draw[->, gray] (-3.2,0) -- (3.2,0)
    node[right] {$x$};
\draw[->, gray] (0,-3.2) -- (0,3.2)
    node[above] {$y$};

% Boundary curves
\draw[blue, thick, variable=\t,
      domain=-3.2:3.2, samples=200]
    plot ({sqrt(1+\t*\t)}, {\t});

\draw[blue, thick, variable=\t,
      domain=-3.2:3.2, samples=200]
    plot ({-sqrt(1+\t*\t)}, {\t});

% Origin
\node[below left] at (0,0) {$0$};
\end{tikzpicture}
\caption{$\Theta_0'=\{(x,y)\in\mathbb R^2:x^2-y^2\leq 1\}$.}
\label{fig:null-space-example2}
\end{figure}
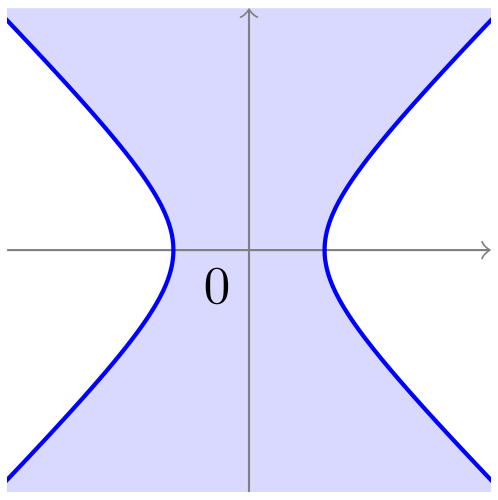

Thus, the boundary is characterized by $\{\eta\in \R^2: (c_{j,s'}^\top\eta)^2-(c_{j,s}^\top\eta)^2=\gamma\},$ which is a hyperbola when $\gamma\neq 0.$ For example, consider $c_{j,s}=[0,1]^\top,$  $c_{j,s'}=[1,0]^\top$ and $\Sigma=\operatorname{diag}(2,1),$ then the null parameter space is illustrated in Figure~\ref{fig:null-space-example2}.

In order to get similar results as Theorem~\ref{thm:p_sel_validity} and Proposition~\ref{prop:quadratic-conditioning}, we need to decompose $Y$ into two parts, i.e. $Y=R+BU$ where $R$ is independent of $U=A_{s,s'}^\top Y.$ Then the goal is to condition on the sufficient statistic $R$ to eliminate nuisance dependence. When we assume $Y\sim N_n(\mu,\sigma^2 I_n),$ $R=\p^\perp_WY$ and $B=A_{s,s'},$  where $\p^\perp_W=I-A_{s,s'}A_{s,s'}^\top,$ and here $R$ and $U$ are independent. In the general case, 
\begin{align*}
    \operatorname{cov}[(I-A_{s,s'}A_{s,s'}^\top)Y,U]&=\operatorname{cov}[(I-A_{s,s'}A_{s,s'}^\top)Y,A_{s,s'}^\top Y]=(I-A_{s,s'}A_{s,s'}^\top)\Sigma A_{s,s'},
\end{align*} which is not necessarily zero. Instead, we can solve for $B$ by requiring that $\operatorname{cov}(Y-BU,U)=0$.
\begin{align}
\label{eq:B}
    \operatorname{cov}(Y-BU,U)= \operatorname{cov}(Y-BA_{s,s'}^\top Y,A_{s,s'}^\top Y)=(I-BA_{s,s'}^\top)\Sigma A_{s,s'}=\Sigma A_{s,s'} - BA_{s,s'}^\top\Sigma A_{s,s'}.
\end{align}

Setting \eqref{eq:B} equal to $0$, we get $B=\Sigma A_{s,s'}(A_{s,s'}^\top\Sigma A_{s,s'})^{-1},$ and thus $R=(I_n-\Sigma A_{s,s'}(A_{s,s'}^\top\Sigma A_{s,s'})^{-1}A_{s,s'}^\top)Y.$ Since $R$ and $U$ are independent, similar results to Theorem~\ref{thm:p_sel_validity} and Proposition~\ref{prop:quadratic-conditioning} can be obtained via similar arguments. The requirement that $\Sigma \succ 0$ is to make sure that $B$ is well-defined.  

The following result is useful for approximating a bounded search region in this general setting.

\begin{lemma}\label{lm:cgf}
    \[\log \operatorname{rESS}(\eta)=-\frac{(\eta-\eta_0)^\top \widehat \Sigma_{\mathcal A_{\eta_0}}(\eta-\eta_0)}{\sigma^4}+O(||\eta-\eta_0||^3),\] where $\widehat \Sigma_{\mathcal{A}_{\eta_0}}=1/|\mathcal A_{\eta_0}| \sum_{b}(u^{(b)}-\bar u)(u^{(b)}-\bar u)^\top$ for $b \in \mathcal A_{\eta_0}.$
\end{lemma}
\begin{proof}
     Consider the empirical cumulant generating function 
 \begin{align*}
     K_n(t)=\log \left(\frac{1}{n}\sum_{i=1}^ne^{t^\top x_i}\right),
 \end{align*} for $t, x_1,\ldots,x_n \in \R^2.$ Since $K_n(t)\in C^\infty(\R^2),$ we apply the second-order Taylor expansion around $t=0$
 \begin{align*}
     K_n(t)=K_n(0)+\nabla K_n(0)^\top t+\frac{1}{2}t^\top \nabla^2K_n(0)t+ O(||t||^3),
 \end{align*} 
 where $K_n(0)=0,$ $\nabla K_n(0)=\bar{u},$ and $\nabla^2K_n(0)=\frac{1}{n}\sum_{i=1}^nu_iu_i^\top - \bar u \bar u ^\top.$ 

Applying this to $\log \operatorname{rESS}(\eta)=2K_n(d/\sigma^2)-K_n(2d/\sigma^2)$ where $d=\eta-\eta_0,$ we get the desired result. 
\end{proof}

Using Lemma~\ref{lm:cgf}, and the fact that we can bound $(\eta-\eta_0)^\top \widehat \Sigma_{\mathcal A_{\eta_0}}(\eta-\eta_0)\le  \lambda_{\max}(\widehat \Sigma_{\mathcal A_{\eta_0}})||\eta-\eta_0||^2,$ given a threshold $\tau$ for $\operatorname{rESS}(\eta),$ it is sufficient to require
\begin{align}
    \lambda_{\max}(\widehat \Sigma_{\mathcal A_{\eta_0}})||\eta-\eta_0||^2&\le -\sigma^4\log \tau\\
    ||\eta-\eta_0||&\le \sigma^2 \sqrt{\frac{-\log \tau}{\lambda_{\max}(\widehat \Sigma_{\mathcal A_{\eta_0}})}},\label{cir}
\end{align} where $\lambda_{\max}$ is the maximum eigenvalue of $\widehat \Sigma_{\mathcal A_{\eta_0}}.$

Equation~\ref{cir} gives us an approximate circle centered at $\eta_0$ within which $\operatorname{rESS(\eta)}\ge \tau.$ Thus, we can restrict the optimization over the unbounded null space $\Theta_0$ to the intersection of this circle and $\Theta_0$. This approach can serve as an extension to Algorithm~\ref{alg:SNIS} and is implemented in Algorithm~\ref{alg:4}.

%%%%%%%%%%%%%%%%%%%%%%%%%%%%%%%%%%%%%%%%%
%%%%%%%%%%%%%% ALGORITHM 3 %%%%%%%%%%%%%%
%%%%%%%%%%%%%%%%%%%%%%%%%%%%%%%%%%%%%%%%%
\begin{algorithm}[htbp]
\caption{Importance-Weighted Bounded-Region Search}
\label{alg:4}
\KwIn{candidate splits $s,s'$, variance $\sigma^2$, number of M.C. draws $B$, the $\operatorname{rESS}\ \tau,$ number of draws $k$}
\KwOut{$\widehat p_{\rm sel}^{(s,s')}$ and $\widehat\eta_{\rm LF}$.}
Compute the constraints defining $\Gamma_{j}^{(s,s')}(\p^\perp_\mathcal{W}y)$\;
Compute the ball $B_r(\eta_0)$ where $r$ is computed from Equation~\ref{cir}\;
Sample $\eta_1,\ldots, \eta_k$ from $\Theta_0 \cap B_r(\eta_0)$\;
Compute $\Tilde p(\eta_i)$ for $i=1,\ldots k$ via reweighting using \eqref{psel_est2}\;
$\widehat\eta_{\rm LF} \gets\operatorname{argmax}_{i}\Tilde p(\eta_i)$ subject to $\operatorname{rESS}\ge \tau$\; 
$\widehat p_{\rm sel}^{(s,s')}
\gets\Tilde p(\widehat\eta_{\rm LF})$\;
\Return{$(\widehat\eta_{\rm LF},\widehat p_{\rm sel}^{(s,s')})$}\;
\end{algorithm}
%%%%%%%%%%%%%%%%%%%%%%%%%%%%%%%%%%%%%%%%%%%%%%%%%%%
%%%%%%%%%%%%%%%%%%%%%%%%%%%%%%%%%%%%%%%%%%%%%%%%%%%

\newpage
\addcontentsline{toc}{section}{References}
\bibliographystyle{unsrtnat}
\bibliography{references}

\end{document}